%% file: PPoPP27.main.tex
\documentclass[sigplan, 10pt, nonacm]{acmart}

\AtBeginDocument{%
  }

\newcommand{\XY}[1]{\textcolor{red}{#1}}

\usepackage{longtable}
\usepackage{booktabs}   
\usepackage{subcaption} 
\usepackage{caption}
\usepackage{svg}
\usepackage{booktabs}
\usepackage{tabularx}
\usepackage{tikz}
\usepackage{comment}
\usepackage{graphicx}
\usepackage{tikz}
\usepackage{pgfplots}
\pgfplotsset{compat=1.18}
\usepackage{array}
\usepackage{multirow}
\usepackage{multicol}
\usepackage{hhline}
\usepackage[export]{adjustbox}
\usepackage{graphicx}
\usepackage{makecell}
\usepackage{bm}
\usepackage{threeparttable}
\usepackage{url}

\usepackage[ruled,vlined]{algorithm2e}
\usepackage{setspace}
\usepackage{algorithmic}
\usepackage{todonotes}
\usepackage{enumitem}

\usepackage{tikz}
\usetikzlibrary{calc}
\usepackage{amsmath}

\usepackage{xcolor}
\usepackage{listings}

\usepackage{hyperref}

\newcommand{\method}{\texttt{QRECON}}
\title[]{{
\input{tex/0.title}
}}

\newcommand{\tsc}[1]{\textsuperscript{#1}}

\providecommand{\tsc}[1]{\textsuperscript{#1}}
\author{Xiangyu Meng\tsc{1,2}, Xiangsheng Zeng\tsc{2}, Cong Ma\tsc{3},
  Zhengyang Bai\tsc{4}, Xun Wang\tsc{2}, Jintao Meng\tsc{5}}
\author{Zhaorui Zhang\tsc{6}, Tao Luo\tsc{1}, Tekin Bicer\tsc{7},
  Mohamed Wahib\tsc{4}, Peng Chen\tsc{4}}

\affiliation{%
  \institution{\tsc{1} A*STAR, Singapore,
    {\small\{x\_meng0420@163.com, luo\_tao@a-star.edu.sg\}}}
  \institution{\tsc{2} China University of Petroleum (East China), China,
    {\small\{Z25070074@s.upc.edu.cn, wangsyun@upc.edu.cn\}}}
  \institution{\tsc{3} Hokkaido University, Japan,
    {\small cong.ma.m1@elms.hokudai.ac.jp}}
  \institution{\tsc{4} RIKEN Center for Computational Science, Japan,
    {\small\{zhengyang.bai@riken.jp, mohamed.attia@riken.jp,
             peng.chen@riken.jp\}}}
  \institution{\tsc{5} Shenzhen Institutes of Advanced Technology,
    Chinese Academy of Sciences, China, {\small jt.meng@siat.ac.cn}}
  \institution{\tsc{6} The Hong Kong Polytechnic University, Hong Kong,
    {\small zhaorui.zhang@polyu.edu.hk}}
  \institution{\tsc{7} Argonne National Laboratory, USA,
    {\small tbicer@anl.gov}}%
  \city{}\country{}%
}
\renewcommand{\shortauthors}{Meng et al.}

\begin{document}


\begin{abstract}
\input{tex/0.abstract}

\end{abstract}
\maketitle
\input{tex/1.body}

\bibliography{ref.bib}



\end{document}

%% file: tex/0.title.tex
A Queue-Theoretic Framework for High-Throughput Computed Tomography

%% file: tex/0.abstract.tex
Filtered Back-Projection (FBP) is a computationally intensive algorithm widely used for 3D Computed Tomography (CT) reconstruction. We propose \method{}, a high-throughput, queue-aware framework for FBP pipelines on heterogeneous compute systems. 
\method{} mathematically formulates the FBP workflow as a binary-controlled queueing system and derives a queue-aware online scheduling strategy.
\method{} dynamically offloads filtering from the GPU to the CPU to reduce GPU compute pressure, while enabling full overlap of CPU/GPU computation and data movement.
\method{} further integrates a high-performance GPU-accelerated FBP kernel design, including cuFFTDx-based filtering(FLT) kernel fusion and a mixed precision Tensor Core Unit (TCU) accelerated back-projection (BP).
Compared to the state-of-the-art (SoTA) implementations, \method{} achieves 1.82$\times$ and 1.84$\times$ speedups on single A100 and H100 GPUs, respectively, and further delivers 1.2--2.3$\times$ speedup on multi-GPU systems, enabling near real-time high-resolution CT reconstruction.

%% file: tex/1.body.tex



\section{Introduction} \label{sec:introduction}
X-ray Computed Tomography (CT) image reconstruction plays an essential role in clinical and scientific applications~\cite{radon2007determination,kak2001principles,feldkamp1984practical,willemink2019evolution,zhang2018regularization,xu2007real,okitsu2010high}. Filtered back-projection (\textit{FBP}) is widely regarded as the standard method in most CT systems due to its efficiency, robustness, and clear mathematical formulation, as described in~\cite{feldkamp1984practical,shepp1974fourier,ramachandran1971three}. 
FBP reconstructs three-dimensional (3D) volumes from hundreds of two-dimensional (2D) projections through filtering (\textit{FLT}) and back-projection (\textit{BP}) operations in a sequential manner.
Although iterative reconstruction (IR) methods such as model-based IR~\cite{fessler2000statistical,thibault2007three,andersen1984simultaneous,palenstijn2015distributed} exist, FBP remains the dominant approach in practice. 

Due to massive data movement and high computational cost, image reconstruction has drawn attention from the high-performance computing community, with many efforts~\cite{hidayetouglu2020petascale, hidayetouglu2019memxct,bicer2017trace,wu2024real,bicer2015rapid,chen2019ifdk,Wang2017Massively3D,wang2019consensus,Cui2013Distributed, chen2021scalable,YOUNESS2022101567} aimed at improving its performance.
Although prior studies~\cite{chillaron2024direct,quintana2022high,ino2010out,chen2021scalable,wu2024real,YOUNESS2022101567} have efficiently optimized individual FBP and provided efficient heterogeneous implementations, they do not directly address online CPU-GPU path selection under changing pipeline backlogs. There are still several performance gaps that limit the scaling performance of FPB.


\begin{figure}[t]
    \centering
    \includegraphics[width=\columnwidth]{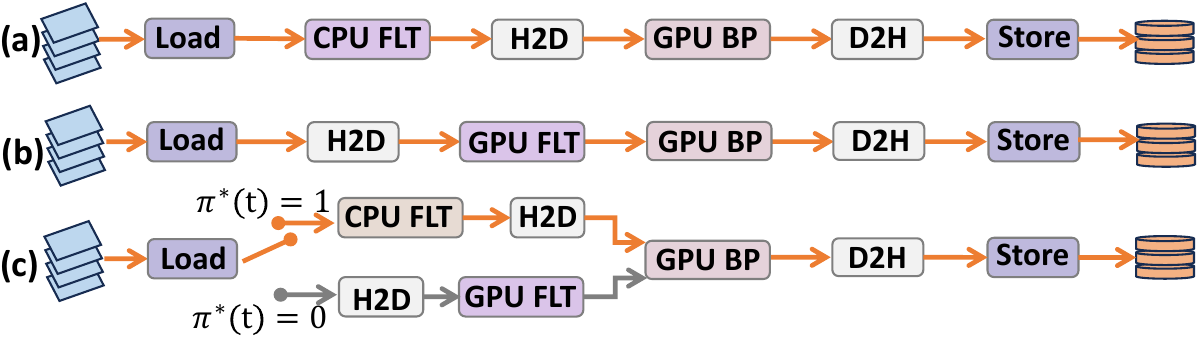} 
    \caption{End-to-end FBP pipelines. 
    \textit{Load} denotes loading a batch of projections; \textit{CPU FLT} and \textit{GPU FLT} indicate filtering on CPU and GPU; \textit{H2D} and \textit{D2H} represent data transfers between host and device; \textit{GPU BP} shows BP computation on GPU; \textit{Store} means volume storing. 
    \textbf{(a)} and \textbf{(b)} are two static pipelines. \textbf{(c)} shows \method{}.
    }
    \label{fig:fpb.pipeline}
\end{figure}


\textbf{Low resource utilization in strong scaling.} As shown in Fig.~\ref{fig:fpb.pipeline}a and \ref{fig:fpb.pipeline}b, the original FBP framework follows a static scheduling on CPU-GPU systems, which assigns FLT to a fixed processor. Such static scheduling cannot dynamically exploit the collaboration of CPU and GPU. Meanwhile, static scheduling cannot continuously match the dynamic pipeline state in strong scaling. As the workload decreases when the computing resource increases, these overheads do not shrink proportionally with the per-GPU computation. Especially under the strong scaling limit, when per-GPU overhead cannot saturate the computing resource. As a result, execution efficiency becomes increasingly sensitive to the real-time pipeline and computing system states. This motivates an online scheduler that observes pipeline pressure and dynamically selects the CPU-FLT or GPU-FLT path for each projection micro-batch.





\textbf{Limited pipeline overlap.}
FBP reconstruction is not purely compute-bound. High-resolution CT reconstructions will load large projection batches and store reconstructed volume blocks through storage, host memory, and GPU memory. Such I/O and host-device transfers are expensive and often appear on the critical path when they are not sufficiently overlapped with computation. The pipeline must coordinate CPU computation, GPU computation, H2D/D2H transfers, and storage I/O to hide the expensive data movement with the allowed dependencies. However, existing FBP pipelines provide limited designs to achieve effective overlap of the expensive data movement with the computing pipeline.


\textbf{Inefficient computing bottleneck.}
BP and FLT dominate the reconstruction calculation runtime. These operations exhibit unique computation patterns. Many state-of-the-art methods make several hardware-accelerated designs to increase the performance of these calculation bottlenecks and achieve high-resolution reconstruction exceeding $4096^3$~\cite{chen2019ifdk,wu2024real,YOUNESS2022101567} for several minutes. Despite prior efforts to design efficient GPU kernels, these approaches still underutilize emerging GPU features such as Tensor Core Units (TCUs) and accelerated libraries like cuFFTDx, limiting computational efficiency. Therefore, further system-level kernel optimization is required to improve pipeline efficiency.

We propose \method{}, a high-throughput queue-aware FBP framework for heterogeneous computing systems. 
\method{} formulates the multi-stage FBP workflow as a queueing system governed by the binary control variable $\pi^*(t)$ (Fig.~\ref{fig:fpb.pipeline}c) and achieves online scheduling via Lyapunov optimization~\cite{neely2010stochastic,georgiadis2006resource}.
The policy relies on the current queue state, incurs negligible runtime overhead, and dynamically balances CPU and GPU workloads.
Using this policy, \method{} adaptively offloads a portion of the FLT workload from the GPU to the CPU to improve utilization of heterogeneous compute resources. \method{} overlaps CPU-GPU computation, host-device data movement, and storage I/O to minimize pipeline stalls and maximize hardware utilization. Furthermore, \method{} leverages mixed-precision TCUs to accelerate BP, and applies kernel fusion to improve FLT efficiency.

Evaluations show that \method{} achieves up to 1.82$\times$ and 1.84$\times$ end-to-end FBP reconstruction speedups on single A100 and H100 GPUs, compared with state-of-the-art implementations across diverse CT datasets and system configurations.
Through system-level kernel optimizations, the BP and FLT GPU kernels achieve speedups of 1.12$\times$ and 4.72$\times$ on A100 and H100 GPUs, respectively. Moreover, \method{} exhibits superior strong scaling to achieve 1.2-2.3$\times$ performance improvement compared to existing implementations for high-resolution image reconstruction (over $2048^3$) on multi-GPU systems.

The contributions of this paper are as follows:
{
\setlength{\leftmargini}{15 pt}
\begin{itemize}
\item We present the queue-aware mathematical formulation of the end-to-end FBP pipeline. Based on this formulation, we derive an analytical control policy for adaptive online scheduling across heterogeneous computing resources.
\item We present the \method{}, which features an efficient pipeline scheduler that overlaps CPU computation, GPU computation, host-device data movement, and storage I/O latency to enhance image reconstruction throughput.
\item We implement optimized GPU kernels for FBP, including memory-efficient FLT via \emph{cuFFTDx} with kernel fusion and mixed-precision, TCU-accelerated BP.
\end{itemize}
}


\section{Background } \label{sec:background}

\subsection{Computed Tomography System}
\begin{figure}[t]
    \centering
    \includegraphics[width=\columnwidth]{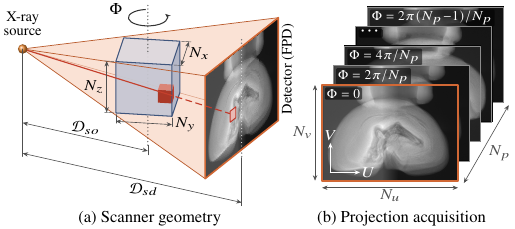} 
    \caption{CT workflow. 
    \textbf{(a)} Scanner geometry, encoded in the projection matrix $M_\phi$.
    \textbf{(b)} Acquisition of projection data during a full rotation of the scanner.
    }
    \label{fig:CBCT}
\end{figure}

As shown in Fig.~\ref{fig:CBCT}a, the Cone-beam Computed Tomography~\cite{feldkamp1984practical} consists of a micro-focus X-ray source and a flat-panel detector (FPD), which serves as the X-ray sensor. The FPD converts X-ray signals transmitted through the 3D object into digital projections of resolution $N_u{\times}N_v$. The pixel pitches along the $U$- and $V$-directions are $\lambda_u$ and $\lambda_v$ (mm/pixel), respectively.
As shown in Fig.~\ref{fig:CBCT}b, the X-ray source rotates over an angular range $360^\circ$ with a step size of $2\pi/N_p$, generating $N_p$ input projections.  
At each angle $\Phi$, a $4\times3$ projection matrix $M_{\Phi}$ describes the geometric mapping from the 3D volume space to the 2D FPD plane, denoting as 
\begin{equation*}
\setlength{\arraycolsep}{0.75pt}
\scriptsize
{\renewcommand{\arraystretch}{1.4}
M_{\Phi}=
\begin{bmatrix}
\lambda_x&0&0&0\\
0&\lambda_y&0&0\\
0&0&\lambda_z&0\\
\frac{\lambda_x N_x}{2}&
\frac{\lambda_y N_y}{2}&
\frac{\lambda_z N_z}{2}&1
\end{bmatrix}}
\!
{\renewcommand{\arraystretch}{1.3}
\begin{bmatrix}
\cos(\Phi)&0&\sin(\Phi)&0\\
-\sin(\Phi)&0&\cos(\Phi)&0\\
0&-1&0&0\\
0&0&\mathcal D_{so}&1
\end{bmatrix}}
\!
{\renewcommand{\arraystretch}{1.2}
\begin{bmatrix}
\frac{\mathcal D_{sd}}{\lambda_u}&0&0\\
0&\frac{\mathcal D_{sd}}{\lambda_u}&0\\
\frac{ N_u}{2}&\frac{ N_v}{2}&0\\
0&0&\mathcal D_{sd}
\end{bmatrix}},
\end{equation*}
where $\mathcal{D}{so}$ is the source-to-object distance and $\mathcal{D}{sd}$ is the source-to-detector distance.

\begin{algorithm}[t]
\footnotesize
\caption{Back-projection algorithm~\cite{rit2014reconstruction}.}
\label{alg:backprojection}
\LinesNumbered
\SetKwFor{ForPar}{for}{do in parallel}{endfor}
\SetKwComment{tcp}{\(\triangleright\) }{}

\KwIn{Filtered projections: $F[N_p][N_v][N_u]$; $M_{\Phi}$ matrix: $M[N_p]$}
\KwOut{Reconstructed volume: $\mathcal{V}[N_z][N_y][N_x]$.}

$\mathcal{V} \gets 0$\tcp*[r]{initialize volume to zeros}

\For{$t \in[0, N_p)$}{
    \ForPar{$(i,j,k)\in[0,N_x)\times[0,N_y)\times[0,N_z)$}{


        $M_{\Phi} = M[t]$\tcp*[r]{projection matrix}
    
        $[u, v, w]^T \gets M_{\Phi}\cdot [i, j, k, 1]^T$\tcp*[r]{coordinate calc}
        
        $[u, v] \gets [u, v]/w$\tcp*[r]{perspective divide}
        
        $\mathcal{V}[k][j][i] \mathrel{+}= \mathcal{I}_{\mathrm{bl}}(F[t], u, v)/w^2$\tcp*[r]{BP \& Acc.}
    }
}

\SetKwProg{Fn}{Function}{}{}
\Fn{\textnormal{$\mathcal{I}_{\mathrm{bl}}$}$(F,u,v)$}{
    $i \gets \lfloor u \rfloor,\; j \gets \lfloor v \rfloor$\;
    $\sigma_u \gets x - i,\; \sigma_v \gets y - j$\;
    \KwRet $(1-\sigma_v)\big[(1-\sigma_u)F[j][i] + \sigma_u F[j][i+1]\big] 
           + \sigma_v\big[(1-\sigma_u)F[j+1][i] + \sigma_u F[j+1][i+1]\big]$\;
}

\end{algorithm}

\subsection{Filtered Back-projection (FBP) Algorithm}
FBP primarily involves a filtering (\textit{FLT}) operation using the FFT convolution, followed by the back-projection (\textit{BP}) operation to accumulate and reconstruct the 3D volume based on the preprocessed input projections.
 
\textbf{Filtering Computation.} The filtering computation adopts a one dimensional Ramp filter~\cite{feldkamp1984practical,kak2001principles} to calculate the convolution in dimension $N_u$ of the projections, which denotes 

\begin{equation}\small
    F_{\Phi}(u,v) = \{\frac{\mathcal{D}_{sd}}{\sqrt{\mathcal{D}(u,v)^2+\mathcal{D}_{sd}}}\cdot P_{\Phi}(u,v)\}*\mathcal{R}_u,
\end{equation}
where {\footnotesize$\mathcal{D}(u,v)^2=(\delta_u(u-N_u/2))^2+(\delta_v(v-N_v/2))^2$}, $P_\Phi$ is the input projection at the rotation radian of $\Phi$, and $\mathcal{R}_u$ denotes the 1D Ramp filter. Using the Fast Fourier Transform (FFT), the convolution complexity can be reduced to $\mathcal{O}(N^2\log(N))$, which is the commonly used approach in the FBP algorithm.

\textbf{Back-projection.}
Alg.~\ref{alg:backprojection} presents the detailed implementation of BP in the commonly used RTK~\cite{rit2014reconstruction} library. The inputs of Alg.~\ref{alg:backprojection} include the filtered projections $F{\in}\mathbb{R}^{N_p{\times}N_v{\times}N_u}$ obtained after filtering processing and the projection matrices $M{\in}\mathbb{R}^{N_p{\times}4\times3}$. 
For each projection $t$, the filtered projection $F[t]$ is back-projected into the reconstruction volume $\mathcal{V}$ using the $M[t]$ at angle $\Phi$.
Specifically, each generated voxel coordinate $(i,j,k)$ first performs computationally intensive \textit{coordinate calculation} to map into the corresponding detector position $(u,v)$ (line 5-6). Then, BP performs a weighted interpolation to calculate the voxel contribution according to the sampled projection pixels retrieved by $(u,v)$.
These contributions are then accumulated into $\mathcal{V}$ over all projections.
After all $N_p$ projections have been processed, the final reconstructed volume $\mathcal{V}$ is obtained as shown in line 7. 
Function $\mathcal{I}_{\mathrm{bl}}(F,u,v)$ performs bilinear interpolation to sample the discrete projection $F$ at the sub-pixel location $(u,v)$.

\section{Related Work}\label{sec:relatedwork}
Control-theoretic approaches have been widely applied to maximize performance in dynamic systems under resource and uncertainty constraints~\cite{chen1994control, miller2009optimization, koole1998structural,weiss2021scheduling,neely2010stochastic}. 
In networking~\cite{neely2010stochastic,10679924,georgiadis2006resource} and computing systems~\cite{yan2018optimal,bi2021lyapunov,filippini2023stochastic,bi2020joint,lee2019online,benditkis2019distributed,dinh2017offloading,bi2018computation,10.1145/3712285.3759775,zeng2020coedge,ye2024asteroid,gao2025accelerating}, queue theory and stochastic control enable adaptive scheduling with performance guarantees. 
In particular, drift-based optimization frameworks provide an effective tool for the design of online control policies~\cite{neely2010stochastic}.
These methods have been applied to cloud computing, edge systems, and distributed workloads for dynamic resource allocation and task scheduling~\cite{lin2004joint, georgiadis2006resource}. 
However, their application to tightly coupled CPU and GPU pipelines remains limited.

Hardware-accelerated image reconstruction has been richly studied over the past decades.
Early efforts~\cite{Swindell1983CTLinac} explored linear accelerators to improve reconstruction in first-generation CT systems. Subsequently, hardware-specific optimizations were extensively studied using FPGAs~\cite{Coric2002FPGA,Xue2006MobileCARM} and application-specific integrated circuits (ASICs)~\cite{wu1991asic}.
Treibig et al.~\cite{treibig2013pushing} and Hofmann et al.~\cite{hofmann2014comparing} further demonstrated significant performance gains using SIMD instructions on Intel Xeon Phi architectures.
Serrano et al.~\cite{Serrano2014Heterogeneous} proposed multi-threaded CPU-based parallelization schemes for tomographic workloads. The Reconstruction Toolkit (RTK)~\cite{rit2014reconstruction} provides standard implementations of FBP and related algorithms on both CPU and GPU platforms. The distributed SIRT~\cite{palenstijn2015distributed} and DMLEM~\cite{Cui2013Distributed} implementations for multi-GPU systems and distributed architectures have also been explored. However, these solutions are often constrained by memory capacity or scalability limitations.
In recent years, Bicer et al.~\cite{hidayetouglu2021memxct,hidayetouglu2020mw,hidayetouglu2019memxct} and Xiao et al.~\cite{Wang2017Massively3D,wang2019consensus} have designed large-scale CT reconstruction by leveraging supercomputers for parallel-beam CT with IR solvers. 
Frameworks such as TIGRE~\cite{biguri2019arbitrarily} provide efficient GPU implementations of iterative methods like MLEM~\cite{Shepp1982ML} and SIRT~\cite{gregor2008computational}, but they typically target single-node setups and focus on iterative algorithm workflows rather than FBP.
Our work is the first to model FBP as a queueing pipeline and derive an online policy for adaptive scheduling across heterogeneous computing resources.

\begin{figure*}[t]
    \centering
    \includegraphics[width=0.98\textwidth]{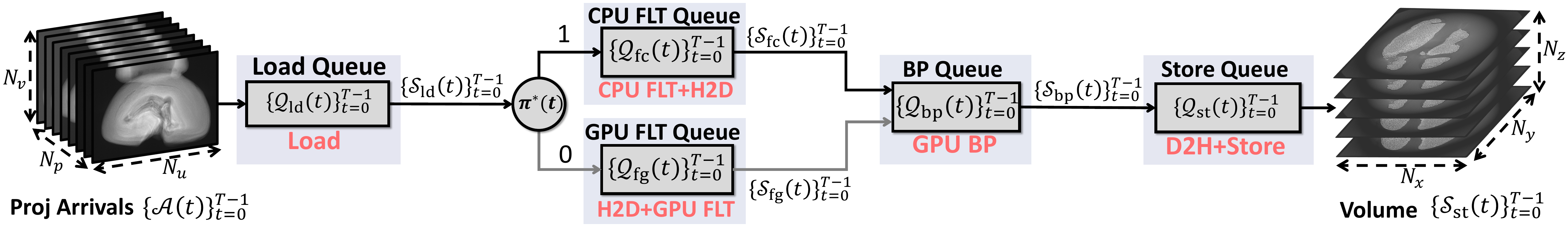} 
    \caption{
        Queue-theoretic FBP pipeline modeling, denoted as \method{}. The FLT (CPU/GPU) and H2D stages in Fig.~\ref{fig:fpb.pipeline}c are unified into a sequential process without intermediate queue buffering, referred to as the \emph{CPU FLT Queue} and \emph{GPU FLT Queue}.
        Data flow is controlled by $\pi^*(t)$: $0$ selects the GPU FLT Queue, $1$ selects the CPU FLT Queue. 
    }
    \label{fig:overview_model}
\end{figure*}

\section{\method{}: Queue-Aware CT Reconstruction}\label{sec:control_model}
\method{} is a high-throughput CT reconstruction framework based on queue-guided pipeline scheduling. It exploits the queue-aware model to characterize the FBP pipeline and derives a binary control policy to determine the FLT execution path for each projection micro-batch (Fig.~\ref{fig:overview_model}). Guided by this policy, an adaptive online pipeline scheduler effectively manages FLT execution and maximizes pipeline overlap through GPU stream groups (Fig.~\ref{fig:overview_pipe}).

\begin{table}[!t]
\small
\caption{Queue definitions in pipeline model, where $Q_i(t)$ denotes the backlog at time slot $t$.}
\setlength\tabcolsep{4pt} 
\begin{tabular}{|c|l|}
\hline
\textbf{Queue Backlog} & \textbf{Description} \\ \hline \hline

$Q_{\mathrm{ld}}(t)$ & Projection loading backlog \\\hline
$Q_{\mathrm{fc}}(t)$ & CPU FLT path backlog (CPU FLT + H2D) \\\hline
$Q_{\mathrm{fg}}(t)$ & GPU FLT path backlog (H2D + GPU FLT) \\\hline
$Q_{\mathrm{bp}}(t)$ & GPU BP queue backlog\\\hline
$Q_{\mathrm{st}}(t)$ & Volume storing backlog (D2H + storing) \\\hline
\end{tabular}\label{tab:queues}
\end{table}

\subsection{Queue Modeling of the FBP Pipeline}

According to Fig.~\ref{fig:fpb.pipeline}a and Fig.~\ref{fig:fpb.pipeline}b, each projection batch or micro-batch follows one of two FLT paths (i.e., CPU or GPU), which differ in pipeline routing while maintaining identical computation and data movement. \textbf{The key insight is to offload part of the FLT stage to the CPU while keeping BP on the GPU, alleviating GPU compute pressure without introducing redundant data movement.} We divide the FBP execution into \(T\) equal-length batch-indexed slots, each of duration \(\Delta_t\). One projection micro-batch arrives in each slot \(t\in\{0,\ldots,T-1\}\). The scheduler routes the newly arrived micro-batch to either the CPU-FLT path \((\pi(t)=1)\) or the GPU-FLT path \((\pi(t)=0)\).
Accordingly, we use a queue-aware model~\cite{chen1994control, miller2009optimization, koole1998structural,weiss2021scheduling} to construct the FBP pipeline in Fig.~\ref{fig:overview_model}.


As shown in Table~\ref{tab:queues} and Fig.~\ref{fig:overview_model}, we use a set of pipeline stages \(\mathcal{I}=\{\mathrm{ld}, \mathrm{fc}, \mathrm{fg}, \mathrm{bp}, \mathrm{st}\}\), corresponding to projection loading, CPU filtering, GPU filtering, back-projection, and storing, respectively, to maintain five queue backlogs
\begin{equation}\small
\bm{Q}(t) = \{Q_i(t)|i\in\mathcal{I}\}
\end{equation}
where each queue captures the runtime pressure of its corresponding pipeline stage. 

For each $t$, the current queue state and processing rate $\widetilde\mu_{i}(t)=1/\delta_i(t)$ is known, where $\delta_i(t)$ is the measured runtime. The next-step rate is predicted by
\begin{equation}\small
\widehat\mu_i(t+1)
=
(1-\alpha)\widehat\mu_i(t)
+
\alpha\widetilde\mu_i(t),
\end{equation}
with initialization of $\widehat{\mu}_{i}(0) = 1/\delta_i(0)$. The $\alpha$ denotes the update factor, and we set $\alpha=0.5$ to balance responsiveness to runtime changes and robustness against short-term profiling noise. The predicted next-step capacity is 
\begin{equation}\small
    \widehat{C}_i(t+1)=\widehat{\mu}_i(t+1)\Delta_t,
\end{equation}



Let $\mathcal{A}(t)$ denote the arrival of the $t$-th projection micro-batch, where $\mathcal{A}(t)=1$. Then, the five queue dynamics in Fig.\ref{fig:overview_model} are denoted by
\begin{equation}\small
\begin{aligned}
Q_{\mathrm{ld}}(t+1)
&=
\left[Q_{\mathrm{ld}}(t)+\mathcal{A}(t)-\mathcal{S}_{\mathrm{ld}}(t)\right]^+, \\
Q_{\mathrm{fc}}(t+1)
&=
\left[Q_{\mathrm{fc}}(t)+\pi(t)\mathcal{S}_{\mathrm{ld}}(t)-\mathcal{S}_{\mathrm{fc}}(t)\right]^+, \\
Q_{\mathrm{fg}}(t+1)
&=
\left[Q_{\mathrm{fg}}(t)+(1-\pi(t))\mathcal{S}_{\mathrm{ld}}(t)-\mathcal{S}_{\mathrm{fg}}(t)\right]^+, \\
Q_{\mathrm{bp}}(t+1)
&=
\left[Q_{\mathrm{bp}}(t)+\mathcal{S}_{\mathrm{fc}}(t)+\mathcal{S}_{\mathrm{fg}}(t)-\mathcal{S}_{\mathrm{bp}}(t)\right]^+, \\
Q_{\mathrm{st}}(t+1)
&=
\left[Q_{\mathrm{st}}(t)+\mathcal{Z}_{\mathrm{bp}}(t)-\mathcal{S}_{\mathrm{st}}(t)\right]^+.
\end{aligned}\label{eq:queue}
\end{equation} 
Here, $\pi(t)\in\{0,1\}$ is the binary FLT path decision, where $\pi(t)=0$ selects the GPU-FLT path and $\pi(t)=1$ selects the CPU-FLT path. The operator $[\cdot]^+=\max\{\cdot,0\}$ ensures the non-negative backlogs.
Based on queue dynamics in Eqn.~\ref{eq:queue}, the processing among is denoted as
\begin{equation}\small
\begin{aligned}
    \mathcal{S}_{\mathrm{ld}}(t)&=\min\{Q_{\mathrm{ld}}(t)+\mathcal{A}(t),C_{\mathrm{ld}}(t)\}\\
    \mathcal{S}_{\mathrm{fc}}(t)&=\min\{Q_{\mathrm{fc}}(t)+\pi(t)\mathcal{S}_{\mathrm{ld}}(t),C_{\mathrm{fc}}(t)\}\\
    \mathcal{S}_{\mathrm{fg}}(t)&=\min\{Q_{\mathrm{fg}}(t)+(1-\pi(t))\mathcal{S}_{\mathrm{ld}}(t),C_{\mathrm{fg}}(t)\}\\
    \mathcal{S}_{\mathrm{bp}}(t)&=\min\{Q_{\mathrm{bp}}(t) +
    \mathcal{S}_{\mathrm{fg}}(t) +
    \mathcal{S}_{\mathrm{fc}}(t),C_{\mathrm{bp}}(t)\}\\
    \mathcal{S}_{\mathrm{st}}(t)&=\min\{Q_{\mathrm{st}}(t) +
    \mathcal{Z}_{\mathrm{bp}}(t),C_{\mathrm{st}}(t)\}
\end{aligned} \label{eq:service}
\end{equation}
Here, $C_i(t)$ denotes the realized capacity. The processing amounts are evaluated in pipeline order. Thus, an FLT result completed during slot \(t\) can immediately enable its BP operation through CUDA events. The processing amounts are normalized workload quantities and may be non-integer.
In the FBP algorithm, volume storage is a one-time terminal operation performed after all projection micro-batches have completed BP. We define $\mathcal{Z}_{\mathrm{bp}}(t)$ as the terminal indicator activated upon completion of BP for the final projection micro-batch. $\mathcal{Z}_{\mathrm{bp}}(t)=0$ for $t\in\{0,...,T-2\}$, and $\mathcal{Z}_{\mathrm{bp}}(t)=1$ for $t=T-1$ after the final BP operation has completed.

\subsection{Scheduling Problem Formulation}

We formulate the scheduling problem as a finite-horizon,
deterministic, queue-aware control problem
\cite{chen1994control,miller2009optimization,
koole1998structural,weiss2021scheduling,
neely2010stochastic}.
Let $\Pi=\{\pi(t)\}_{t=0}^{T-1}$ denote the FLT routing
decisions. We define the downstream completion amount of
batch-indexed slot $t$ as
\begin{equation}
\small
\mathcal{P}(\pi,t)
=
\begin{cases}
\mathcal{S}_{\mathrm{bp}}(t),
& t=0,\ldots,T-2,\\
\mathcal{S}_{\mathrm{st}}(t),
& t=T-1.
\end{cases}
\label{eq:completion}
\end{equation}
For a non-final projection micro-batch, completion is
measured by $\mathcal{S}_{\mathrm{bp}}$. For the final micro-batch,
completion is measured by the one-time terminal $\mathcal{S}_{\mathrm{st}}$.
The finite-horizon queue-aware problem is
formulated as
\begingroup
\small
\begin{subequations}\label{eq:solve}
\begin{align}
\max_{\Pi}\quad
& \frac{1}{T}
\sum_{t=0}^{T-1}\mathcal{P}(\pi,t),
\label{eq:solvea}\\
\text{s.t.}\quad
& 0\le Q_i(t)\le Q_i^{\max},
\quad
\forall i\in\mathcal{I},\
t=0,\ldots,T-1,
\label{eq:solveb}\\
& \pi(t)\in\{0,1\},
\quad
t=0,\ldots,T-1.
\label{eq:solvec}
\end{align}
\end{subequations}
\endgroup
Eqn.~\ref{eq:solvea} maximizes the long-term throughput, while Eqn.~\ref{eq:solveb} constrains the queue backlogs to remain bounded over the execution horizon. In our deterministic setting, the condition $Q_{i}^{max}$ reflects practical system available memory and pipeline capacity limits.



\begin{figure*}[!t]
    \centering
    \includegraphics[width=\textwidth]{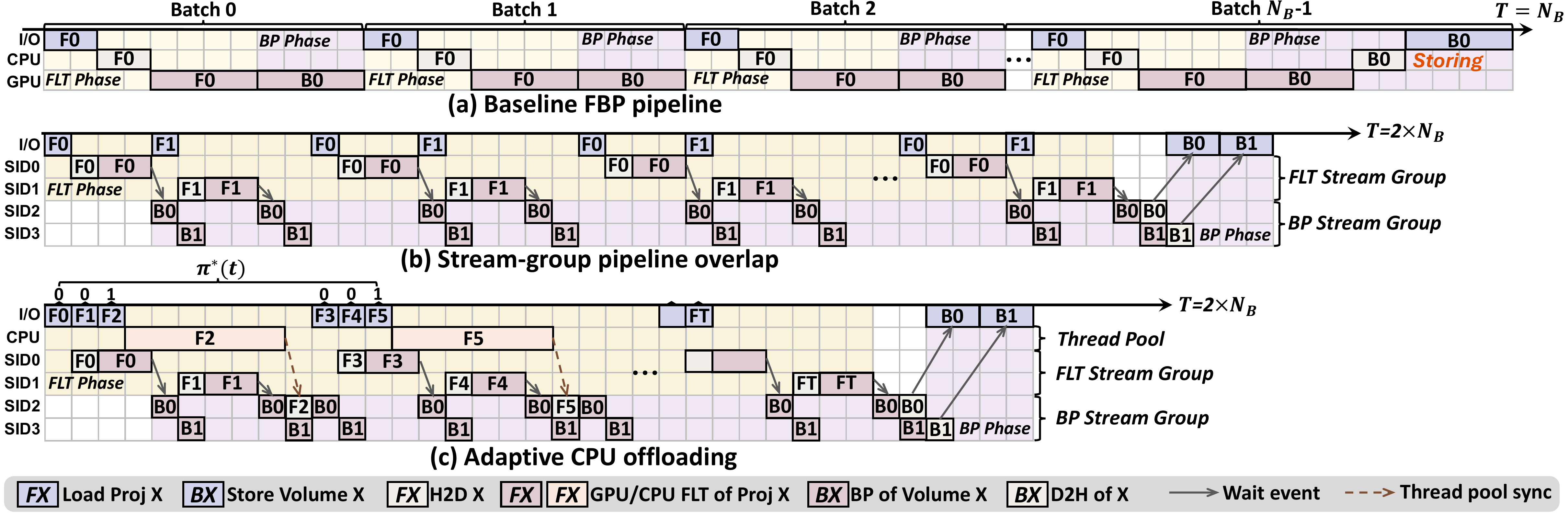} 
    \caption{
    Design of control-guided pipeline in \method{}.
    \textbf{(a)} Baseline FBP pipeline in \emph{RealFBP}~\cite{wu2024real}.
    \textbf{(b)} Stream-group pipeline overlap.
    \textbf{(c)} Adaptive CPU offloading guided by the control policy of \method{}.
    }
    \label{fig:overview_pipe}
\end{figure*}

\subsection{Queue-aware Scheduling Policy}

Directly solving Eqn.~\ref{eq:solve} requires future
pipeline states and processing rates that are unavailable at
runtime. For each batch $t$, the $\bm{Q}(t)$ and the $\widetilde\mu_i(t)$ are known, while the next state is unknown. For each candidate \(\pi\in\{0,1\}\), the scheduler substitutes the predicted complete amount \(\widehat{\mathcal{P}}(\pi,t+1)\), and queue dynamics \(\widehat{\mathbf Q}(\pi,t+1)\) via Eqn.~\ref{eq:completion} and \ref{eq:queue}. We define the Lyapunov
function and the predicted one-step drift as
\begin{equation}
\small
\begin{aligned}
\mathcal{L}(\mathbf{Q}(t))
&=
\frac{1}{2}
\sum_{i\in\mathcal{I}}Q_i^2(t),\\
\Delta(\pi,t)
&=
\mathcal{L}\left(
\widehat{\mathbf{Q}}(\pi,t)
\right)
-
\mathcal{L}\left(
\mathbf{Q}(t)
\right).
\end{aligned}
\label{eq:lyapunov}
\end{equation}
We then define the drift-plus-penalty as
\begin{equation}
\small
\mathcal{J}(\pi,t)
=
\Delta(\pi,t)
-
V\widehat{\mathcal{P}}(\pi,t+1),
\label{eq:drift_penalty}
\end{equation}
where $V>0$ controls the trade-off between queue-backlog
reduction and downstream completion progress. Since all
queue backlogs and processing amounts are normalized, we use
$V=1$ in our implementation.
The per-slot scheduling decision is
\begin{equation}
\small
\pi^*(t)
=
\arg\min_{\pi\in\{0,1\}}
\mathcal{J}(\pi,t).
\label{eq:per_slot_u}
\end{equation}
Since the decision is binary, 
$\Delta\mathcal{J}(t)
=
\mathcal{J}(1,t)
-
\mathcal{J}(0,t)$ can be calculated.
The resulting online policy is
\begin{equation}
\small
\pi^*(t)
=
\begin{cases}
1, & \Delta\mathcal{J}(t)<0,\\
0, & \Delta\mathcal{J}(t)\ge 0,
\end{cases}
\label{eq:ut}
\end{equation}
where $\pi^*(t)=1$ selects the CPU-FLT path and
$\pi^*(t)=0$ selects the GPU-FLT path.
The drift term steers work away from congested pipeline
stages, while the completion term promotes downstream BP
progress for non-final micro-batches and terminal storage
progress for the final micro-batch. Since the scheduler
evaluates only two candidate actions over a fixed number of
pipeline queues, its computational complexity is
$O(1)$ per micro-batch.

\begin{figure*}[!t]
    \centering
    \includegraphics[width=\textwidth]{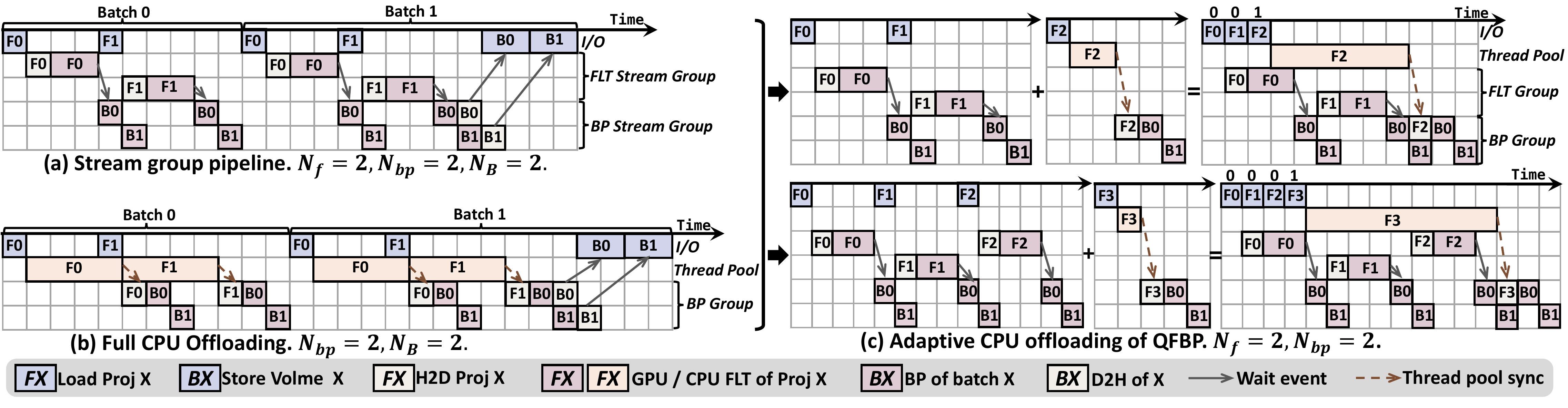} 
    \caption{
    Adaptive CPU offloading approach. \textbf{(a)} Stream group pipeline scheduling for two-batch FBP. \textbf{(b)} Fully CPU-offloaded pipeline for two-batch FBP. \textbf{(c)} Adaptive scheduling combining (a) and (b) under control policy {\footnotesize$\{\pi^*(t)\}^{T-1}_0$}.
    }
    \label{fig:offload}
\end{figure*}

\subsection{Queue Dynamics and Throughput Analysis}
\label{subsec:stability}

The scheduling policy in \method{} is employed as an online congestion indicator rather than as a proof of stochastic stability.
For each scheduling batch, \method{} evaluates the CPU-FLT and GPU-FLT candidates by predicting their next queue states $\widehat{\mathbf{Q}}(t+1,\pi)$ and calculating $\Delta\mathcal{J}(t)$, which directly reflects the computing pressure of CPU and GPU. By selecting the candidate according to the $\pi^*(t)$, \method{} steers work away from congested stages and keeps the pipeline flow smoother, increasing the opportunity for CPU-GPU overlap and sustained throughput in practice. FBP reconstruction is a finite-horizon deterministic workload, the queue limits model practical memory and pipeline-capacity constraints rather than asymptotic stochastic-stability conditions.

\subsection{Control-Guided Pipeline Scheduling}

According to Fig.~\ref{fig:overview_pipe}a, the baseline pipeline~\cite{wu2024real} divides the projections into $N_B$ batches, with $N_m$ projections per batch, based on the GPU memory capacity. However, each batch will cause calculation stalls during the projection loading and volume storing, which degrades the computing hardware utilization. We devise an adaptive pipeline scheduling approach to efficiently orchestrate the I/O, FLT, and BP stages and to maximize computing resource utilization based on the resulting decision $\pi^*(t)$.




\subsubsection{Stream-Group Pipeline Overlap} 

Based on the five pipeline stages in $\mathcal{I}$, we can divide them into the \emph{FLT phase}(i.e., $\{\mathrm{ld},\mathrm{fc},\mathrm{fg}\}$) and the \emph{BP phase}(i.e., $\{\mathrm{bp},\mathrm{st}\}$) according to the different forms of parallelism. For each projection batch, the FLT phase first parallelizes over $N_m$ projections to generate $N_m$ filtered projections. The BP phase then waits for $N_m$ filtered projections to finish and parallelizes over the $N_x{\times}N_y{\times}N_z$ voxels, accumulating the pixel values of the $N_m$ filtered projections to the corresponding voxels. We devise a stream-group pipeline with two CUDA stream groups (i.e., FLT stream group and the BP stream group) to decouple filtering from back-projection and overlap computation with data movement, as shown in Fig.~\ref{fig:overview_pipe}b.



In this design, each projection batch in Fig.~\ref{fig:overview_pipe}a is divided into $N_f$ projection micro-batches (\textit{F0--F1}) along $N_p$ and $N_{bp}$ volume micro-batches (\textit{B0--B1}) along $N_z$. Each projection micro-batch is assigned to an FLT stream, while each volume micro-batch is assigned to a BP stream, which leverages asynchronous stream scheduling to overlap data movement with FLT and BP computation.
Two stream groups follow a producer-consumer dependency. Each FLT stream produces filtered projection micro-batches, and all BP streams consume these filtered projections to update their assigned volume micro-batch. We design stream-level coordination to enforce this dependency. Specifically, after an FLT stream finishes a projection micro-batch, \method{} records a \texttt{cudaEvent}. All BP streams use \texttt{cudaStreamWaitEvent} to trigger asynchronous BP execution and data movement once the filtered data from the corresponding FLT stream becomes available. This event-driven \texttt{cudaEvent} enables fine-grained coordination while avoiding the global synchronization barrier on both GPU and CPU.

\subsubsection{Adaptive CPU Offloading}

\begin{algorithm}[t]
\footnotesize
\caption{Implementation of \method{} with GPU streams and control-guided pipeline optimization.}
\label{alg:QFBP}
\LinesNumbered
\SetKwFor{ForPar}{for}{do in parallel}{endfor}
\SetKwComment{tcp}{\(\triangleright\) }{}
\SetKwComment{Comment}{// }{}

\KwIn{Number of projection micro-batch: $T$; Number of FLT stream: $N_f$; Number of BP stream:$N_{bp}$; FLT CPU buffer: $F_{\mathrm{c}}$ }
\KwOut{Reconstructed volume: $\mathcal{V}_c$}
$S_f,S_{bp},E_f, E_{bp} \leftarrow$ InitGPUStreams($N_f$, $N_{bp}$)\;
$\bm{Q},\widehat\mu\leftarrow$ InitQueues()\tcp*[r]{Init queue parameters}
\For{$t \in [0,T)$}{
$s \leftarrow t \bmod N_f$ \tcp*[r]{GPU FLT stream ID}

$\widetilde{\mu}_{\mathrm{ld}}$$\leftarrow$Load($F_{c}, t$)\tcp*[r]{\mbox{Load a proj micro-batch}}
$Q_{\mathrm{ld}}, \widehat\mu_{\mathrm{ld}}\leftarrow$UpdateQueue($Q_{\mathrm{ld}}$, $\widehat{\mu}_{\mathrm{ld}}$, $\widetilde\mu_{\mathrm{ld}}$)\tcp*[r]{update $Q_{\mathrm{ld}}$}

$\pi^*(t)\leftarrow \arg\min_{\pi\in\{0,1\}} \mathcal{J}(t,\pi,\bm{Q},\widehat\mu)$ \tcp*[r]{\mbox{\color{blue}use Equation~\ref{eq:ut}}}
\If{$\pi^*(t)=1$}{
    
    $\widetilde{\mu}_{\mathrm{fc}}\leftarrow$CPU\_FLT($F_{c}$)\tcp*[r]{CPU FLT}
    $\widetilde{\mu}_{\mathrm{fc}}\leftarrow$H2D($F_g[s],F_{c},S_f[s],\widetilde{\mu}_{\mathrm{fc}}$)\tcp*[r]{H2D}
    $Q_{\mathrm{fc}}$, $\widehat\mu_{\mathrm{fc}}\leftarrow$UpdateQueue($Q_{\mathrm{fc}}$, $\widehat{\mu}_{\mathrm{fc}}$, $\widetilde\mu_{\mathrm{fc}}$)\tcp*[r]{update $Q_{\mathrm{fc}}$}
}
\ElseIf{$\pi^*(t)=0$}{
    $\widetilde{\mu}_{\mathrm{fg}}\leftarrow$H2D($F_g[s],F_{c},S_f[s]$)\tcp*[r]{H2D}
    $\widetilde{\mu}_{\mathrm{fg}}\leftarrow$GPU\_FLT($F_g[s],S_f[s]$)\tcp*[r]{\color{blue}as in Listing~\ref{list:1d5pt.reorder}}
    $Q_{\mathrm{fg}}$, $\widehat\mu_{\mathrm{fg}}\leftarrow$UpdateQueue($Q_{\mathrm{fg}}$, $\widehat{\mu}_{\mathrm{fg}}$, $\widetilde\mu_{\mathrm{fg}}$)\tcp*[r]{update $Q_{\mathrm{fg}}$}
}
cudaEventRecord($E_{f}[s],S_f[s]$) \;
\For{$b \in[0,N_{bp})$}{
    cudaStreamWaitEvent($E_{f}[s],S_{bp}[b]$)\;
    GPU\_BP($\mathcal{V}_g[b],F_g[s],S_{bp}[b]$)\tcp*[r]{\color{blue}as in Alg.~\ref{alg:async}}
    }
    cudaEventRecord($E_{bp}[s]$, $\widetilde{\mu}_{\mathrm{bp}}$)\tcp*[r]{GPU BP runtime}
    $Q_{\mathrm{bp}}$, $\widetilde\mu_{\mathrm{bp}}\leftarrow$UpdateQueue($Q_{\mathrm{bp}}$, $\widehat{\mu}_{\mathrm{bp}}$, $\widetilde\mu_{\mathrm{bp}}$)\tcp*[r]{update $Q_{\mathrm{bp}}$}
    

\If{$t = T-1$}{
\For{$b \in [0,N_{bp})$}{
    $\widetilde{\mu}_{\mathrm{st}}\leftarrow$D2H($\mathcal{V}_c[b], \mathcal{V}_g[b], S_{bp}[b], \widetilde{\mu}_{\mathrm{st}}$)\tcp*[r]{D2H}
    $\widetilde{\mu}_{\mathrm{st}}\leftarrow$Store($\mathcal{V}_c[b],S_{bp}[b], \widetilde{\mu}_{\mathrm{st}}$)\tcp*[r]{store}
    }
    $Q_{\mathrm{st}}$, $\widetilde\mu_{\mathrm{st}}\leftarrow$UpdateQueue($Q_{\mathrm{st}}$, $\widehat{\mu}_{\mathrm{st}}$, $\widehat\mu_{\mathrm{st}}$)\tcp*[r]{update queue}
}
}
\end{algorithm}


The full FLT CPU offloading strategy (Fig.~\ref{fig:offload}b) overlaps CPU-based FLT with GPU-based BP but cannot hide H2D. Full GPU stream-group strategy (Fig.~\ref{fig:offload}a) hides H2D using CUDA streams, but cannot overlap FLT and BP on a single GPU.
We devise an adaptive CPU offloading scheme based on the online policy {\footnotesize$\{\pi^*(t)\}^{T-1}_0$} as shown in Fig.~\ref{fig:overview_pipe}c, where the detailed implementation is illustrated in Fig.~\ref{fig:offload}. We first treat each projection micro-batch as the minimal scheduling unit and organize CPU execution using a thread pool, partitioning available physical cores into an I/O thread pool, an FLT thread pool, and a main thread for task coordination. Under the coordination of the main thread, each thread pool concurrently performs data movement and computation for each micro-batch $t$ in the background, without interference.
For the GPU path (i.e., $\pi(t)=0$), projection micro-batch $t$ follows the stream group FBP pipeline scheduling in Fig.~\ref{fig:offload}a. For the CPU path (i.e., $\pi(t)=1$), projection micro-batch $t$ follows the offloading scheme in Fig.~\ref{fig:offload}b. By integrating these two paths under the $\pi^*(t)$, we construct a unified pipeline that combines CPU and GPU execution in Fig.~\ref{fig:offload}c. Compared to Fig.~\ref{fig:offload}a and \ref{fig:offload}b, the FLT operation and data movement can be fully overlapped, through CPU-GPU collaboration.

\subsubsection{\method{} Implementation}

Alg.~\ref{alg:QFBP} shows the implementation of \method{}. This method first initializes the FLT stream group $S_f$ with $N_f$ CUDA streams and the BP stream group $S_{bp}$ with $N_{bp}$ CUDA streams(line 1), where $E_f$ and $E_{bp}$ denote the CUDA event used for lightweight synchronization. Then, the algorithm initializes thread pools, queues backlog $\bm{Q}$ and rate $\mu$(line~2). After the initialization, the main thread iteratively issues execution requests, including the projection loading (lines 5-6), FLT operation according to policy $\pi^*$ (lines 7-16), BP operation (lines 17-20), and storing the volume(lines 21-26). Under the coordination of the main thread, CUDA streams and thread pools execute asynchronously without interference.

\section{GPU-Accelerated FBP Kernels}\label{sec:kernel_opt}

We design efficient GPU-accelerated FBP kernels to accelerate the \method{} bottlenecks, including \emph{cuFFTDx}-based FLT kernel fusion and the TCU-accelerated BP. 



\subsection{cuFFTDx-Based FLT Kernel Fusion}

The original FLT operation is memory-bound, comprising a cuFFT-based implementation with several auxiliary kernels. We use thread-level \emph{cuFFTDx} to redesign the FLT stage by fusing FFT operations into a single kernel, as shown in Listing~\ref{list:1d5pt.reorder}.
The original pipeline includes five memory-bound kernels (Pad, cuFFT forward, filtering, cuFFT inverse, and UnPad). Using \emph{cuFFTDx}, these are fused at the thread level, allowing the entire filtering operation to execute on CUDA cores without redundant data movement.

\input{listing/fftdx}
\begin{figure}[t]
    \centering
    \includegraphics[width=0.95\columnwidth]{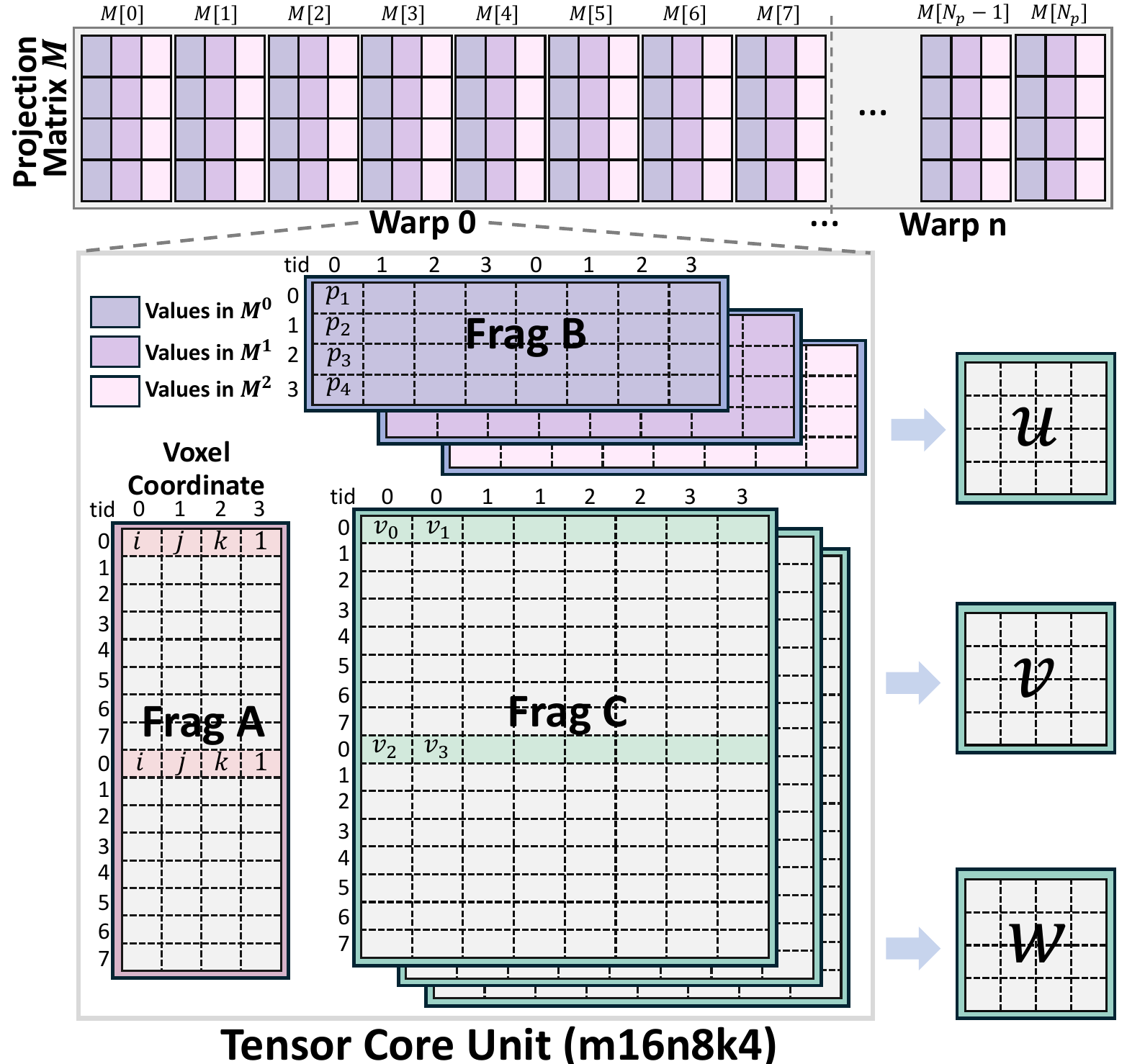} 
    \caption{
    TCU-optimized coordinate calculation for BP.
    }
    \label{fig:tensorcore}
\end{figure}




\subsection{TCU-Accelerated CUDA BP Kernel}





\begin{algorithm}[t]
\footnotesize
\caption{Hiding memory traffic latency via \textit{cp.async} in TCU-accelerated BP kernel.}
\label{alg:async}
\LinesNumbered
\SetKwFor{ForPar}{for}{do in parallel}{endfor}
\SetKwComment{tcp}{\(\triangleright\) }{}
\SetKwComment{Comment}{// }{}
\KwIn{Filtered projections $F$; Projection matrices $M$.}
\KwOut{Reconstructed 3D volume $\mathcal{V}[N_z][N_y][N_x]$.}
\SetKwProg{Fn}{BackProjectionAsync}{}{}
\_\_global \Fn{($\mathcal{V},F,M_{\Phi}$)}{
$t_{sr}\leftarrow 0$; $t_{sw}\leftarrow 0$; $t_{rw}\leftarrow 0$ \tcp*[r]{Initialization}
CreateVID($A$)\tcp*[r]{Thread-level voxel coord}
\_\_shared\_\_ $S[M_t{\times}N_{stage}]$ \tcp*[r]{{Shared-memory buffer}}
\For{$i \in [0,N_{stage}-1)$}{

    $idx \leftarrow i{\times}M_t + warpId{\times}32 + laneId$\;
    CopyAsync($S[idx],\ M[idx]$) \tcp*[r]{{\color{blue}cp.async $M_{\phi}$}}
    
    AsyncCommitGroup() \tcp*[r]{{async\_commit\_group}}
    $t_{sr} \leftarrow t_{sr} + 1$;
    $t_{sw} \leftarrow t_{sw} + 1$\;
}
WaitGroup($N_{stage}-2$) \tcp*[r]{{Wait first buffer}}
\For{$i \in [0,N_{loop})$}{
\If{$i > 0$}{
        WaitGroup($N_{stage}-2$) \tcp*[r]{{Wait complete}}
        $t_{rw} \leftarrow (t_{rw} + 1) \bmod N_{stage}$\;
    }
    Load($B,\ S[t_{rw}]$) \tcp*[r]{{Shared mem to reg}}
    \If{$t_{sr} < N_{loop}$}{
        
        $src \leftarrow t_{sr}{\times}M_t + warpId{\times}32 + laneId$\;
        $dst \leftarrow t_{sw}{\times}M_t + warpId{\times}32 + laneId$\;
        CopyAsync($S[dst],\ M[src]$) \tcp*[r]{{\color{blue}cp.async}}
        
        $t_{sr} \leftarrow t_{sr} + 1$\;
        $t_{sw} \leftarrow (t_{sw} + 1) \bmod N_{stage}$\;
        AsyncCommitGroup()\;
    }
    MMA\_BP($B,\ A,\ V,\ F$) \tcp*[r]{{\color{blue}mma.m16n8k4}}
}
}

\end{algorithm}

\subsubsection{Mixed-Precision TCU-Accelerated BP}
Fig.~\ref{fig:tensorcore} illustrates the design of the TCU-accelerated BP kernel. By reordering $M$ into three sub-matrices $\{M^i\}_{i=0}^2$~\cite{wu2024real}, the coordinate computation can be reformulated into three matrix multiplications between the $N_x{\times}N_y{\times}N_z{\times}4$ homogeneous voxel coordinate matrix $A$ and three $N_p{\times}4$ sub-matrices $M^i$ to exploit the TCU acceleration. TF32 only retains 10-bit mantissa in TCU operations.
RealFBP adopts a precision recovery technique~\cite{ootomo2022recovering}, by mapping the projection computation to two TF32 \texttt{mma} operations. However, it introduces redundant calculations. 
We devise a mixed precision TCU-accelerated BP approach. This approach first uses TF32 to compress the voxel matrix and the projection sub-matrix. Then the TF32 \textit{\textbf{mma.m16n8k4}} instruction is directly applied to compute the corresponding V-axis detector index $v$, U-axis detector index $u$, and projection depth $w$, where each thread holds four elements of these variables. Finally, each thread performs interpolation using $v$, $u$, and $w$ to update the voxels. 
Compared with state-of-the-art implementation~\cite{wu2024real}, our design adopts TF32 for mixed-precision projection computation, reducing arithmetic instructions by approximately 33\%.

\subsubsection{Overlapping Shared Memory Data Transfers}
Coordinate computation loads \(N_p \times 3 \times 4\) elements of \(M\) from global memory into registers, introducing substantial data-movement overhead. Ampere and newer GPUs provide the PTX instruction \textit{cp.async}, which transfers data directly from global to shared memory without staging it in registers. Alg.~\ref{alg:async} uses this instruction to overlap memory transfers with BP computation.
The algorithm initializes the global-read, shared-write, and register-read pointers $t_{gr}$, $t_{sw}$, and $t_{rw}$ (line~3). It then constructs thread-level voxel coordinates $A$ in the \textit{mma} layout and allocates an $N_{stage}$ stage shared memory buffer $S$ (lines~4--5). The first $N_{stage}-1$ buffers are prefetched using \textit{cp.async} and \textit{cp.async.commit\_group}, followed by \textit{cp.async.wait\_group} to ensure that the first buffer is ready (lines~6--13).
The main loop waits for completed copies, loads data from shared memory into registers, issues the next asynchronous copy, and performs TCU-accelerated BP (lines~15--26). This pipeline hides global-memory latency behind BP computation and improves throughput.

\begin{table}[!t]
\small
\caption{Configuration of the evaluated datasets.}
\renewcommand\arraystretch{1.2}
\resizebox{\linewidth}{!}
{
\setlength\tabcolsep{2pt} 
\begin{tabular}{|c|c|c|c|c|c|c|c|c|c|c|}
\hline
\textbf{ID} & \textbf{Dataset Name} & \textbf{Data Size} & $N_p$ & $N_v$ & $N_u$ &$\lambda_u/\lambda_v$ & $\mathcal{D}_{so}$ & $\mathcal{D}_{sd}$  & $\delta_r$ & $\delta_c$  \\ 
\hline \hline

\textit{D0}& Tomo\_27~\cite{de2018tomobank}&\multirow{3}{*}{17.90GB}& \multirow{3}{*}{1800} & \multirow{3}{*}{1335} & \multirow{3}{*}{2004} & \multirow{3}{*}{0.025} & \multirow{3}{*}{250.0} & \multirow{3}{*}{100.0} & 0.25 & 25 \\ \cline{1-2}\cline{10-11}
\textit{D1}& Tomo\_28~\cite{de2018tomobank}&&  &  &  &  &  &  & 0.25 & 26 \\ \cline{1-2}\cline{10-11}
\textit{D2}& Tomo\_29~\cite{de2018tomobank}&&  &  &  &  &  &  & 0.20 & 27 \\ 
\hline

\textit{D3} & Tomo\_30~\cite{de2018tomobank}& 0.82GB& 720 & 445 & 668 & 0.075 & 350.0 & 250.0 & 0.2 & -10 \\ 
\hline
\textit{D4}& Shepp-Logan~\cite{shepp1974fourier}& 8.00GB & 2048 & 1024 & 1024 & 0.12 & 800.0 & 500.0  & 0 & 0 \\ \hline

\textit{D5}& Coffee Bean~\cite{biguri2019arbitrarily}& 178.00GB & 6401 & 1998 & 3728 & 0.0346 & 151.7 & 16.0  & 0 & -0.63 \\ \hline
\textit{D6}& Bumblebee~\cite{biguri2019arbitrarily}& 47.00GB & 3142 & 2000 & 2000 & 0.2 & 672.5 & 39.8  & 0 & 1.03 \\ 
\hline

\end{tabular}
\label{tab:config}
}
\end{table}

\begin{figure}[t]
    \centering
    \begin{subfigure}{0.48\linewidth}
        \centering
        \includegraphics[width=0.95\linewidth]{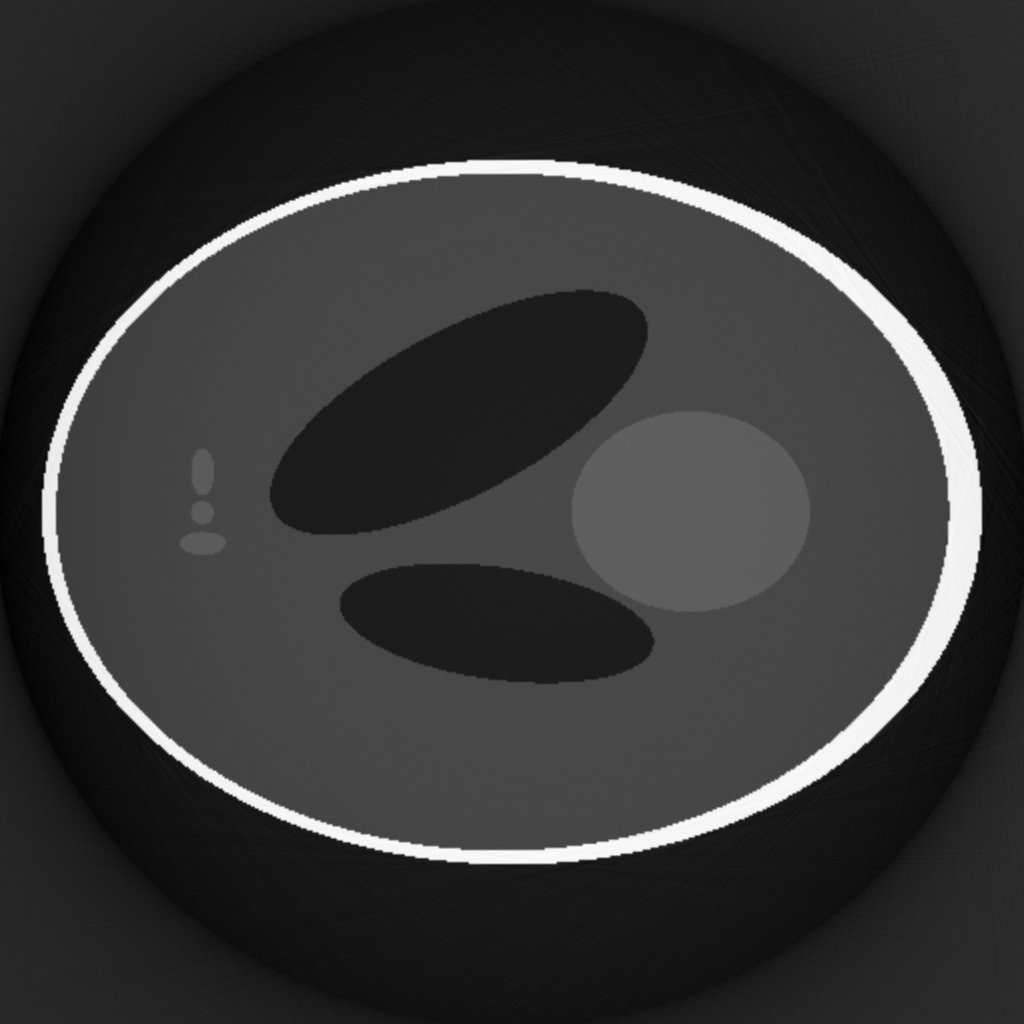}
        \caption{Shepp-Logan~\cite{shepp1974fourier}.}
        \label{fig:opperf_shepp}
    \end{subfigure}    
    \begin{subfigure}{0.48\linewidth}
        \centering
        \includegraphics[width=0.95\linewidth]{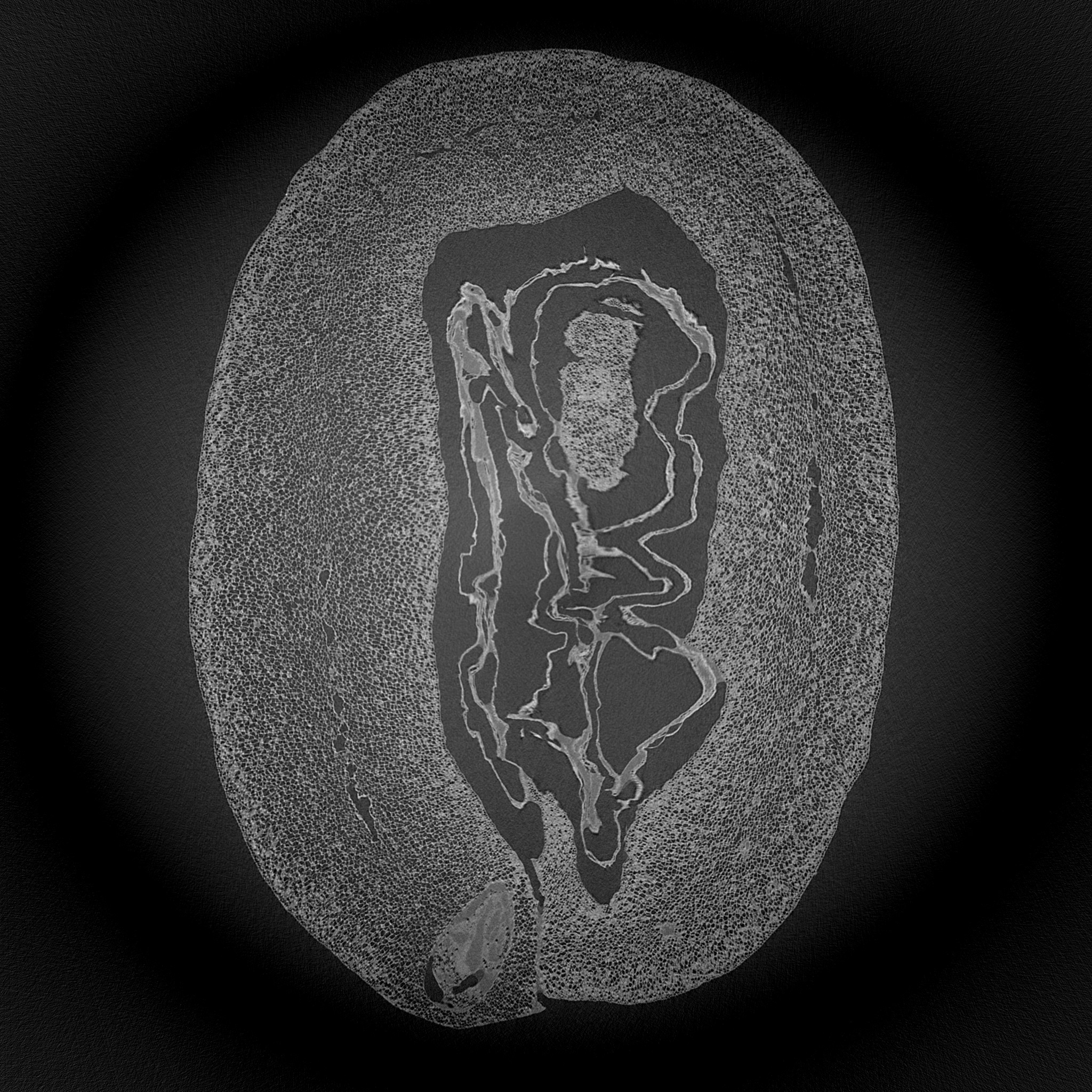}
        \caption{Coffee Bean~\cite{biguri2019arbitrarily}.}
        \label{fig:opperf_coffe}
    \end{subfigure}
    \caption{Slices from $4096^3$ volumes reconstructed by \method{}.}
    \label{fig:accuracy}
\end{figure}

\begin{table}[t]
\footnotesize
\renewcommand\arraystretch{1.2}
\setlength{\tabcolsep}{1pt}
\caption{End-to-end FBP performance compared to the \emph{RealFBP}~\cite{wu2024real} baseline on single A100 and H100 GPUs.}
\centering
\resizebox{\linewidth}{!}
{
\begin{tabular}{|c|c|c|c|c|c||ccc||ccc|}
\hline
\multirow{2}{*}{\textbf{ID}} 
& \multirow{2}{*}{$T$} 
& \multirow{2}{*}{\textbf{$N_{bp}$}} 
& \multirow{2}{*}{$N_m'$} 
& \multirow{2}{*}{\textbf{$N_{x|y|z}$}} 
& \multirow{2}{*}{\textbf{Memory}} 
& \multicolumn{3}{c||}{\textbf{A100 GPU System}} 
& \multicolumn{3}{c|}{\textbf{H100 GPU System}} \\
\cline{7-12}
& & & & &  
& RealFBP(s)
& \method{}(s) 
& \textbf{Speedup}
& RealFBP(s)
& \method{}(s) 
& \textbf{Speedup} \\

\hline
\hline



\textit{D2} & 7 & 2 & 296 & $512^\mathrm{3}$ & 24.36GB & 8.95  & 3.66  & $\bm{2.45\times}$ & 4.64 & 3.2 & $\bm{1.45\times}$ \\
\textit{D2} & 7 & 2 & 296 & $1024^\mathrm{3}$ & 27.86GB & 15.06  & 10.02   & $\bm{1.50\times}$   & 10.42 & 6.184 & $\bm{1.68\times}$ \\
\textit{D2} & 7 & 4 & 296 & $2048^\mathrm{3}$ & 55.86GB & 107.03   & 49.83  & $\bm{2.15\times}$   & 86.43 & 30.80 & $\bm{2.81\times}$ \\ \hline \hline

\textit{D3} & 6 & 2 & 120 & $512^\mathrm{3}$ & 1.64GB & 2.08  & 0.77  & $\bm{2.71\times}$  & 1.63 & 0.59 & $\bm{2.77\times}$ \\
\textit{D3} & 6 & 2 & 120 & $1024^\mathrm{3}$ & 5.143GB & 8.06   & 4.16   & $\bm{1.94\times}$   & 6.84 & 2.38 & $\bm{2.87\times}$ \\
\textit{D3} & 6 & 4 & 120 & $2048^\mathrm{3}$& 33.14GB & 56.56   & 26.12   & $\bm{2.17\times}$   & 46.08 & 14.94 & $\bm{3.08\times}$ \\ \hline \hline

\textit{D4} & 7 & 2 & 336 & $512^\mathrm{3}$ & 11.00GB & 21.26  &4.18  & $\bm{5.09\times}$  & 9.30 & 7.14 & $\bm{1.30\times}$ \\
\textit{D4} & 7 & 2 & 336 & $1024^\mathrm{3}$ & 14.5GB & 32.71   & 18.54   & $\bm{1.76\times}$   & 13.33 & 12.00 & $\bm{1.11\times}$ \\
\textit{D4} & 7 & 4 & 336 & $2048^\mathrm{3}$ & 42.5GB & 122.10   & 110.29   & $\bm{1.11\times}$   & 88.78 & 71.55 & $\bm{1.24\times}$ \\ \hline \hline

\textit{D5} & 39 & 2 & 168 & $512^\mathrm{3}$ & 38.35GB & 34.7 & 31.361  & $\bm{1.11\times}$  & 43.97 & 39.26 & $\bm{1.12\times}$ \\
\textit{D5} & 43 & 2 & 152 & $1024^\mathrm{3}$ & 38.25GB & 77.78   & 57.44   & $\bm{1.35\times}$   & 57.38 & 44.33 & $\bm{1.29\times}$ \\
\textit{D5} & 39 & 4 &168 & $2048^\mathrm{3}$ & 69.85GB & 334.98  & 168.06  & $\bm{1.99\times}$  & 217.23 & 93.38 & $\bm{2.33\times}$ \\ \hline \hline

\textit{D6} & 7 & 2 & 520 & $512^\mathrm{3}$ & 63.23GB & 17.13  & 7.78   & $\bm{2.20\times}$  & 24.13 & 14.96 & $\bm{1.61\times}$ \\
\textit{D6} & 7 & 2 & 520 &$1024^\mathrm{3}$ & 66.73GB & 47.17   & 38.17   & $\bm{1.24\times}$   & 22.60 & 22.60 & $\bm{1.00\times}$ \\
\textit{D6} & 10 & 4 &320 & $2048^\mathrm{3}$  & 70.61GB & 181.87  & 168.07  & $\bm{1.08\times}$  & 127.16 & 121.85 & $\bm{1.04\times}$ \\
\hline

\end{tabular}
}
\label{tbl:performance}
\end{table}

\section{Evaluation}

\subsection{Experimental Setup}

\textbf{Datasets.} As shown in Table~\ref{tab:config}, the datasets include six real-world datasets (bone local (Tomo\_27), bone local stone (Tomo\_28), candie local (Tomo\_29), smiling sample (Tomo\_30), Coffee Bean (Fig.~\ref{fig:opperf_coffe}), and Bumblebee) and the synthetic Shepp-Logan (Fig.~\ref{fig:opperf_shepp}) dataset. Here, $\delta_r$ and $\delta_c$ denote detector offsets along the U and V axes.

\begin{figure*}[!t]
    \centering
    \includegraphics[width=\textwidth]{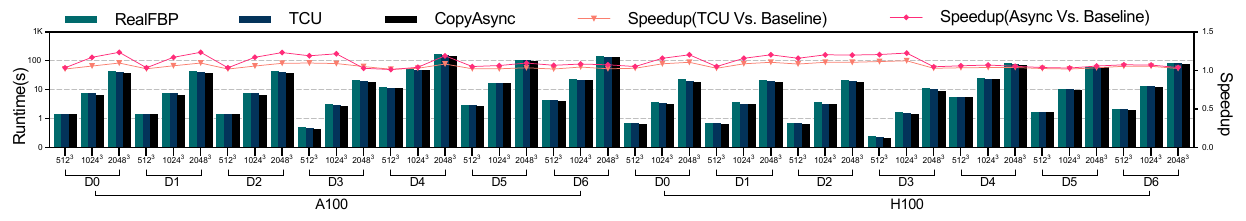}%
    \makebox[0pt][l]{%
        \raisebox{0pt}[0pt][0pt]{%
    \begin{tikzpicture}[remember picture, overlay]
        \draw (-15,2.64) node[above] {{\footnotesize\cite{wu2024real}}} ;

    \end{tikzpicture}
    }
    }
    \caption{Step-by-step optimizations of our TCU-accelerated BP kernel compared with the state-of-the-art \emph{RealFBP}~\cite{wu2024real}. RealFBP denotes the baseline BP kernel, TCU is our mixed-precision, computation-reduced TCU-accelerated version, and CopyAsync is our kernel optimized using \texttt{cp.async}.}
    \label{fig:tcu}
\end{figure*}
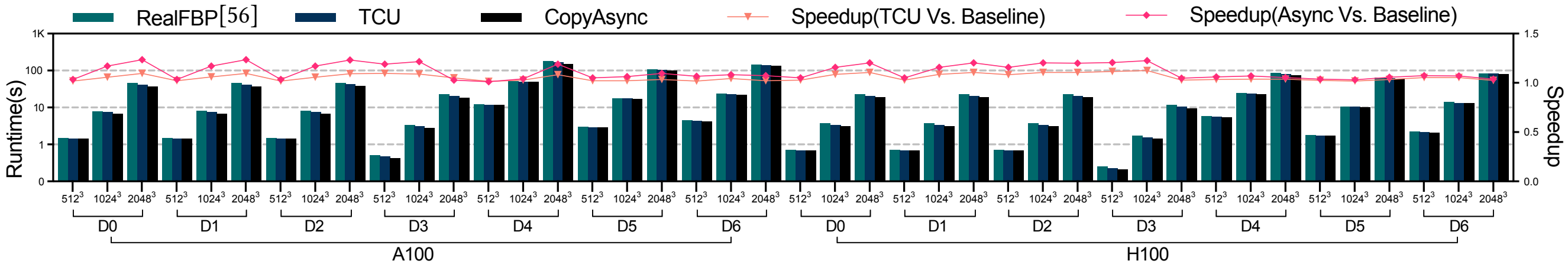

\textbf{Environments.} We evaluate \method{} on two multi-GPU systems equipped with Nvidia H100 and A100 GPUs and an Intel Xeon 8358 CPU (128 cores). All systems run Linux with CUDA 12. For CPU-based FLT, we use the Intel IPP library for efficient FFTs on the CPU. We mainly construct FLT stream groups of number $N_f$ and BP stream groups of number $N_{bp}$. For $N_{bp}$, we restrict the volume micro-batch size to 512 along $N_z$ and enforce $N_{bp}{\geq}2$. For $N_f$, we first allocate a dedicated CUDA stream for the CPU path, then initialize the remaining CUDA streams based on available GPU memory capacity.


\textbf{Baselines.} 
We compare the performance with RTK~\cite{rit2014reconstruction} library, scalable GPU-accelerated image reconstruction library \emph{iFDK}~\cite{chen2019ifdk}, and the state-of-the-art(SoTA) TCU-accelerated FBP framework~\cite{wu2024real} (i.e., \emph{RealFBP}). RTK supports only a single GPU, whereas \emph{iFDK} and \emph{RealFBP} target multi-GPU systems. Since \emph{iFDK} exhibits performance comparable to RTK, we use RTK and \emph{RealFBP} for kernel-level evaluations, and \emph{RealFBP} together with \emph{iFDK} for scalability evaluation.

\textbf{Scaling implementation.} We follow the same scaling design compared to the \emph{RealFBP}~\cite{wu2024real} during the strong scaling evaluations, which evenly spreads computing workload to multi-GPUs and leverages the NCCL communication library~\cite{nvidia_nccl} to optimize the inter-GPU communications.

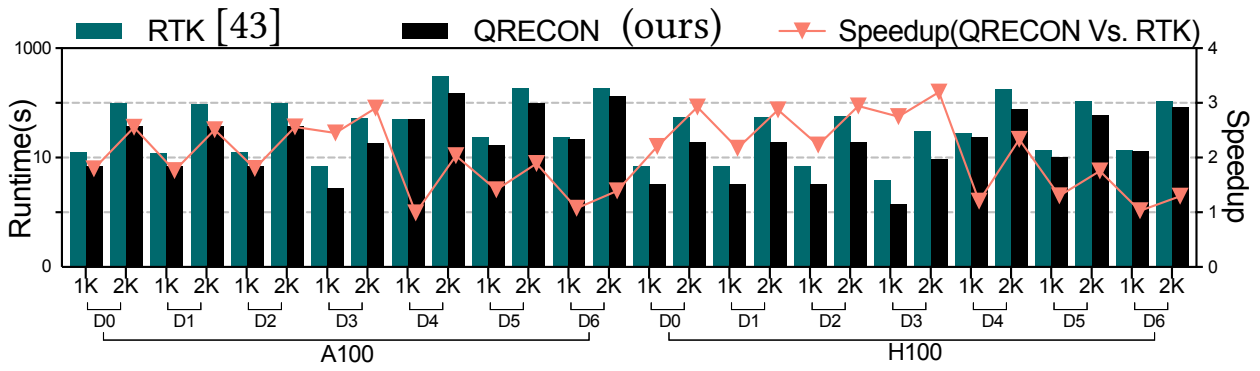
\begin{figure}[t]
    \centering
    \includegraphics[width=\columnwidth]{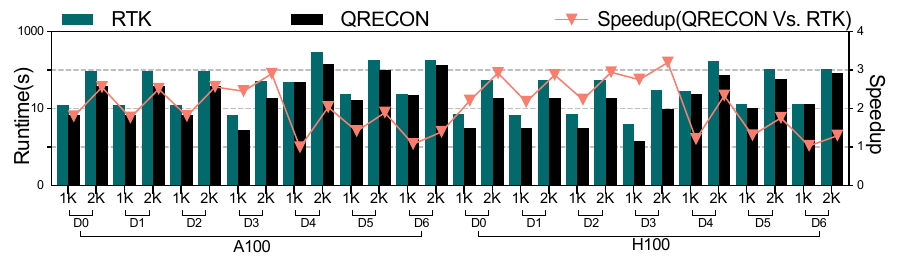}%
    \rlap{%
        \begin{tikzpicture}[remember picture, overlay]
            \node[above] at (-6.75,2.1)
                {\footnotesize\cite{rit2014reconstruction}};
            \node[above] at (-3.95,2.1)
                {\footnotesize(ours)};
        \end{tikzpicture}%
    }%
    \caption{Performance evaluation of the BP operation compared to the
    RTK~\cite{rit2014reconstruction} implementation, where 1K denotes $1024^3$ and 2K denotes $2048^3$}
    \label{fig:RTKBP}
\end{figure}

\begin{figure}[t]
    \centering
    \includegraphics[width=\columnwidth]{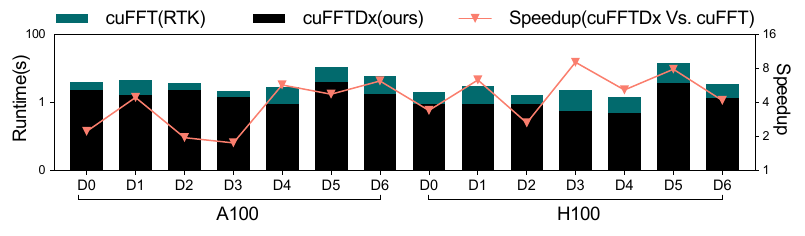} 
    \caption{Performance evaluation of the FLT operation compared to the RTK~\cite{rit2014reconstruction} implementation.
    }
    \label{fig:FLT}
\end{figure}

\begin{figure}[!t]
    \centering
    \begin{subfigure}{\columnwidth}
        
        \includegraphics[width=\columnwidth]{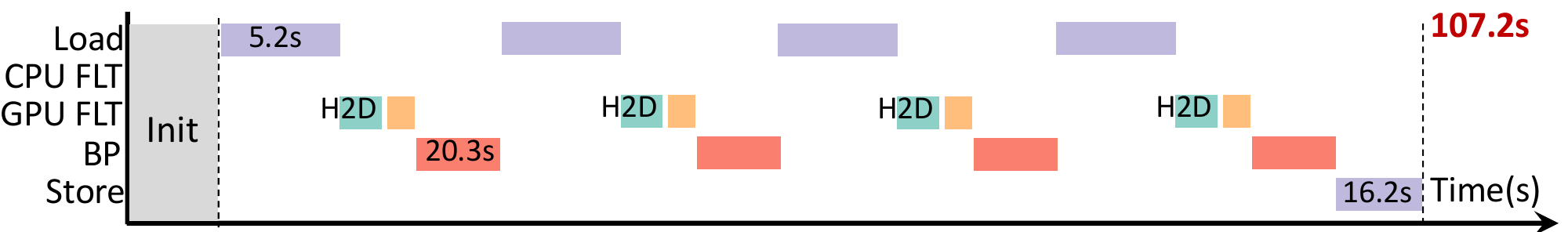}
        \caption{Static scheduling of \emph{RealFBP}~\cite{wu2024real} (FLT entirely on GPU).}
        \label{fig:1}
    \end{subfigure}    
    \begin{subfigure}{\columnwidth}
        
        \includegraphics[width=\columnwidth]{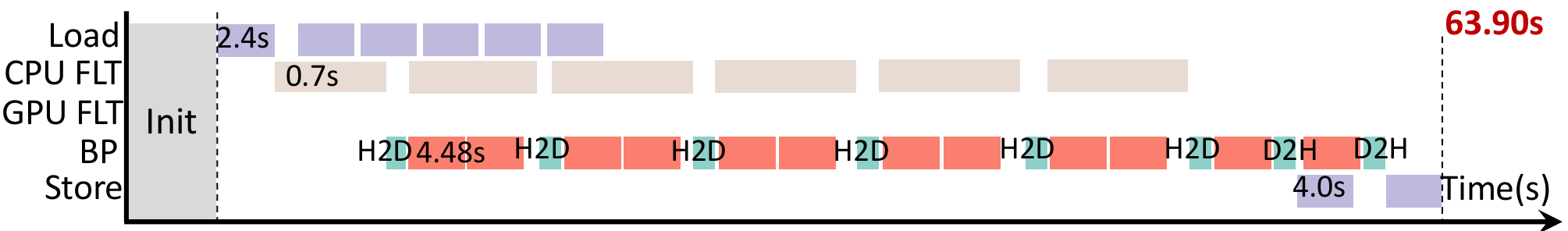}
        \caption{$\pi^*(t)\equiv1$ scheduling (FLT entirely on CPU).}
        \label{fig:2}
    \end{subfigure}
    \begin{subfigure}{\columnwidth}
        
        \includegraphics[width=\columnwidth]{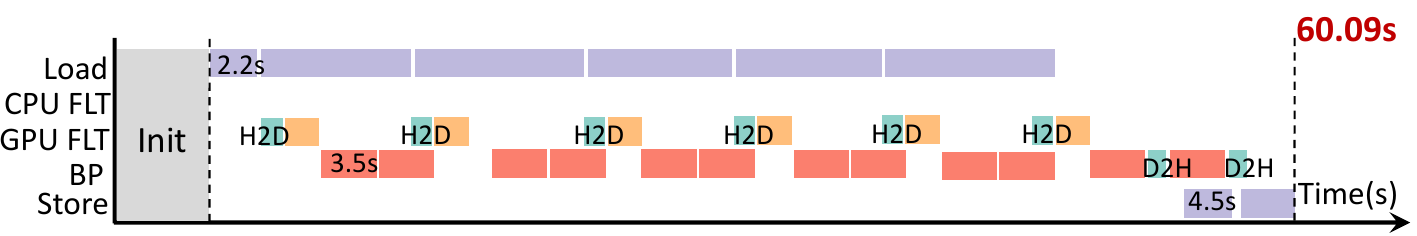}
        \caption{$\pi^*(t)\equiv0$ scheduling (FLT entirely on GPU).}
        \label{fig:3}
    \end{subfigure}    
    \begin{subfigure}{\columnwidth}
        
        \includegraphics[width=\columnwidth]{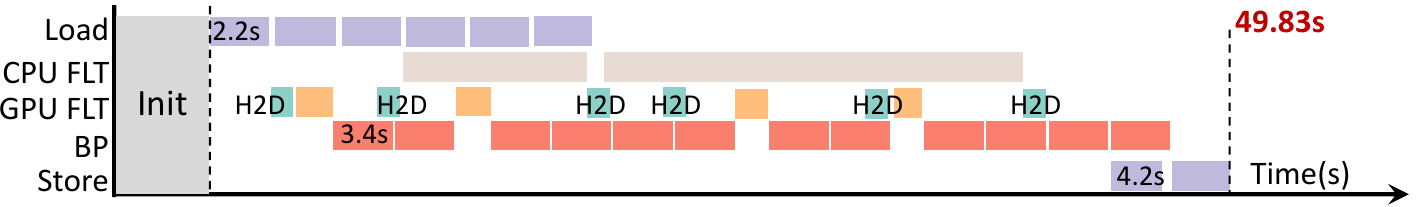}
        \caption{Scheduling $\pi^*(t)\in$~\method{} with FLT offloaded to CPU.}
        \label{fig:4}
    \end{subfigure}
    \caption{Comparison of end-to-end pipeline scheduling strategies for the $2048^3$ Tomo\_29 reconstruction on a single A100 GPU, as profiled by Nvidia Nsight Systems.
    }
    \label{fig:pipeline}
\end{figure}


\subsection{Accuracy Evaluation}
We evaluate reconstruction accuracy on the Shepp-Logan phantom and the Coffee Bean dataset using three widely adopted full-reference metrics: root mean square error (RMSE), peak signal-to-noise ratio (PSNR), and structural similarity index measure (SSIM)~\cite{10.1109/TIP.2003.819861}. As visualized in Fig.~\ref{fig:accuracy}, \method{} achieves high reconstruction fidelity for high-resolution volumes. On the Coffee Bean dataset, \method{} attains an RMSE of $4.01\times10^{-3}$, a PSNR of 47.84 dB, and an SSIM of 0.986. On the Shepp-Logan dataset, the corresponding metrics are $3.35\times10^{-3}$, 49.5 dB, and 0.995, respectively. These results indicate that \method{} are highly consistent with the reference implementation, despite adopting mixed TF32 precision. 





\begin{figure*}[!t]
    \centering
    \includegraphics[width=\textwidth]{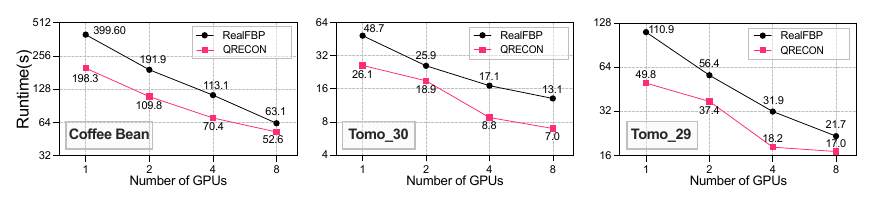}%
    \makebox[0pt][l]{%
        \raisebox{0pt}[0pt][0pt]{%
    \begin{tikzpicture}[remember picture, overlay]
        \draw (-12.25,3.05) node[above] {{\footnotesize\cite{wu2024real}}} ;
        \draw (-6.75,3.05) node[above] {{\footnotesize\cite{wu2024real}}} ;
        \draw (-1.15,3.05) node[above] {{\footnotesize\cite{wu2024real}}} ;
        \draw (-12.24,2.8) node[above] {{\tiny(ours)}} ;
        \draw (-6.73,2.8) node[above] {{\tiny(ours)}} ;
        \draw (-1.13,2.8) node[above] {{\tiny(ours)}} ;
    \end{tikzpicture}
    }
    }
    \caption{Strong scaling performance for $2048^3$ reconstruction on multi-GPU systems. \emph{RealFBP} denotes the state-of-the-art implementation in~\cite{wu2024real}. Results show strong scalability with increasing GPUs and efficient distributed execution of \method{}.}
    \label{fig:strong}
\end{figure*}
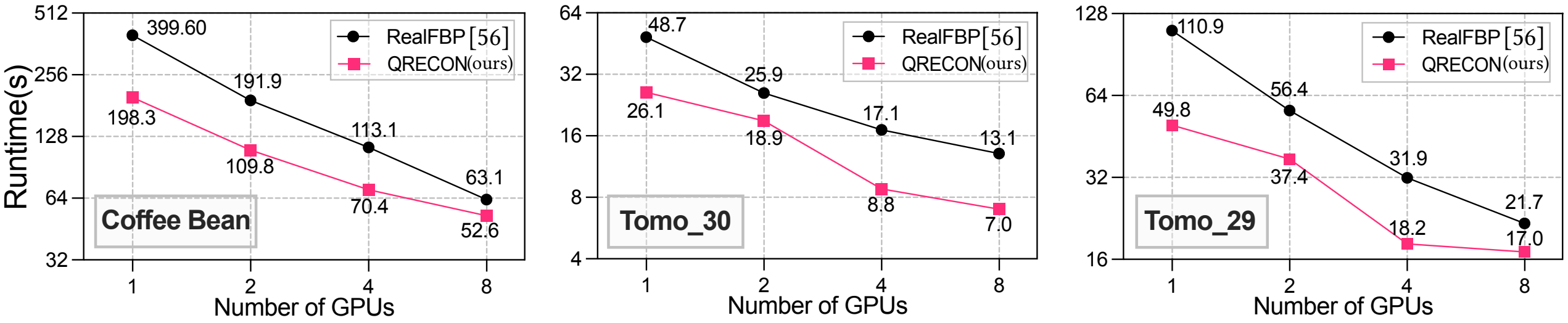

\subsection{End-to-End FBP Reconstruction Performance}

We evaluate the end-to-end reconstruction performance of \method{} in Table~\ref{tbl:performance} compared to the RealFBP baseline, which is the SoTA TCU implementation.
As shown in Table~\ref{tbl:performance}, \method{} consistently outperforms RealFBP across all datasets, achieving up to $1.82\times$ and $1.84\times$ end-to-end speedup on A100 and H100 systems, respectively. The gains are more significant for large-scale, data-intensive workloads (e.g., $2048^3$ reconstruction).
These improvements denote \method{} can efficiently orchestrate CPU-GPU collaboration and effectively overlaps computation with data movement.




\subsection{Performance Evaluation of \method{} GPU Kernels}

This section evaluate the kernel performance of the \method{}. According to Fig.~\ref{fig:tcu}, we first present a step-wise breakdown evaluations to compare the SoTA \emph{RealFBP}~\cite{wu2024real}.
Results show that the mixed-precision TCU acceleration achieves approximately 1.05$\times$ speedup over the BP in \emph{RealFBP}, indicating that the TCU reformulation effectively reduces computational cost while preserving high performance. Further incorporating the AsyncCopy optimization improves performance to around 1.12$\times$ over \emph{RealFBP}, demonstrating that \textit{cp.async} enables effective overlap between data movement and computation, improving overall kernel efficiency.


We further compare \method{} with the RTK library in Fig.~\ref{fig:RTKBP}. The original tiling strategy in RTK limits its scalability to scale large computing workloads. For fair comparison, we retain RTK’s kernel with the same tiling strategy as \method{} to satisfy GPU memory constraints.In Fig.~\ref{fig:RTKBP}, the BP kernel outperforms RTK across all evaluated workloads, achieving an average speedup of 2.0$\times$. The performance gains become more pronounced in compute-intensive scenarios, where the speedup exceeds 2.5$\times$, highlighting the effectiveness of the proposed TCU-based reformulation.
Furthermore, we compare the performance of the FLT operation implemented with \emph{cuFFTDx} against the SoTA \emph{cuFFT} in RTK. The \emph{cuFFTDx} achieves substantial performance gains, with an average speedup of approximately 4.7$\times$.
These results indicate that the proposed kernel fusion optimization effectively mitigates data movement overhead.


\subsection{End-to-End Pipeline Scheduling Analysis}

We analyze the performance of the compute pipeline using Nvidia Nsight Systems to assess the effectiveness of \method{} on a single A100 GPU.
We use the Tomo\_29 $2048^3$ reconstruction task to compare four pipelines with different $u$, as shown in Fig.~\ref{fig:pipeline}. Compared to the baseline batched FBP pipeline (Fig.~\ref{fig:pipeline}a) in \emph{RealFBP}~\cite{wu2024real}, the proposed stream-group-based overlapping schemes (Fig.~\ref{fig:pipeline}b-d) achieve up to 2.15$\times$ speedup. The results indicate that \method{} effectively overlaps I/O and host-device data movement through CUDA stream groups.

We further evaluate the control-guided pipeline derived from the queue-theoretic model in \method{} (Fig.~\ref{fig:pipeline}d) against two static strategies: full CPU filtering (Fig.~\ref{fig:pipeline}b) and full GPU filtering (Fig.~\ref{fig:pipeline}c). The results show that the full CPU FLT pipeline can effectively hide the filtering computation by offloading it to the CPU, but fails to hide the subsequent H2D transfers. In contrast, the full GPU FLT pipeline can effectively overlap H2D transfers using asynchronous CUDA streams, but cannot fully hide the GPU filtering computation. Compared with these static strategies, \method{} achieves more effective overlap between FLT and BP stages through coordinated CPU-GPU collaboration, leading to an additional speedup of up to 1.21$\times$.
The performance gains of \method{} clearly demonstrate that control-based CPU offloading eases GPU workload by effective CPU-GPU collaboration.

\begin{figure}[!t]
    \centering
    \includegraphics[width=\columnwidth]{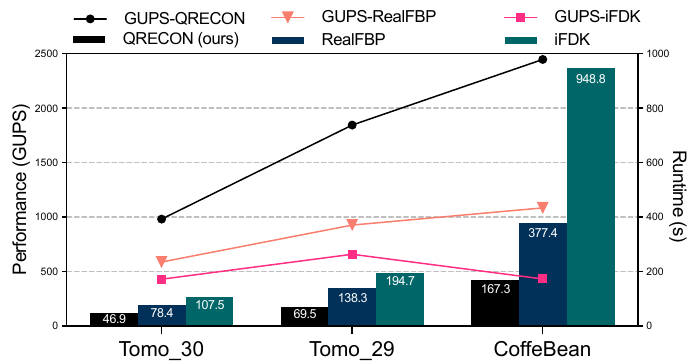}%
    \rlap{
    \smash{%
    \begin{tikzpicture}[remember picture, overlay]
        \draw (-3.65,3.65) node[above] {{\footnotesize\cite{wu2024real}}} ;
        \draw (-1.15,3.65) node[above] {{\footnotesize\cite{chen2019ifdk}}} ;
    \end{tikzpicture}
    }
     }%
    \caption{Performance comparison of \method{} against state-of-the-art frameworks for $4096^3$ image reconstruction on three real-world datasets using eight A100 GPUs.}
    \label{fig:gups}
\end{figure}
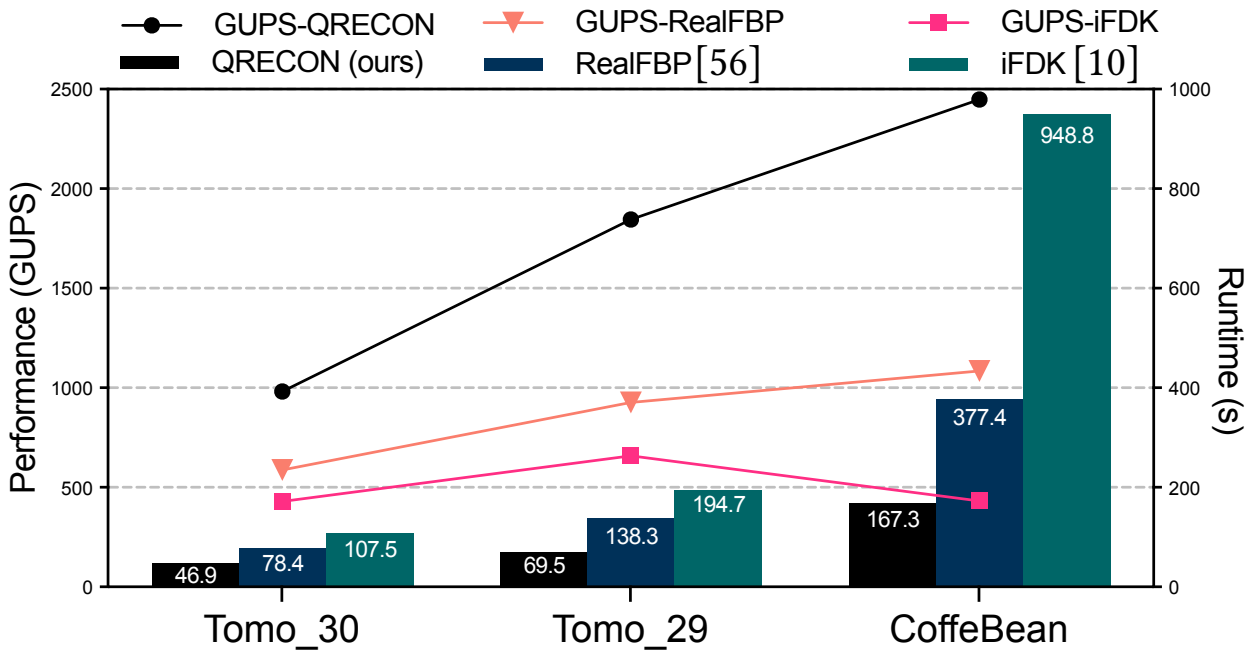

\subsection{Scalability Evaluation on Multiple GPUs}
We evaluate the scalability of \method{} on a multi-GPU system.
As RTK cannot scale to multi-GPUs, we use \emph{RealFBP}~\cite{wu2024real} and \emph{iFDK}~\cite{chen2019ifdk} as baselines on an A100 multi-GPU platform. We adopt Giga-Updates Per Second (GUPS) as the performance metric, defined as {\footnotesize$\frac{N_p \cdot N_x \cdot N_y \cdot N_z}{\mathcal{T} \cdot 2^{30}}$}, where $\mathcal{T}$ denotes the end-to-end runtime.
We conduct strong scaling experiments for $2048^3$ volume reconstruction from a single GPU to eight GPUs on three real-world datasets (i.e., Coffee Bean, Tomo\_30, and Tomo\_29). 
As shown in Fig.~\ref{fig:strong}, \method{} achieves 973.5, 847.1, and 822.9 GUPS, accelerating by factors of $1.2\times$, $1.9\times$, and $1.2\times$ over the state-of-the-art \emph{RealFBP}~\cite{wu2024real}, with parallel efficiencies of 47.1\%, 46.6\%, and 36.6\%, respectively. 
We further evaluate $4096^3$ volume reconstruction on these datasets against \emph{iFDK} and \emph{RealFBP}, as shown in Fig.~\ref{fig:gups}. As illustrated in Fig.~\ref{fig:gups}, \method{} achieves near real-time reconstruction, reaching 982.4, 1846.7, and 2448.1 GUPS, which correspond to approximately $1.7$-$2.3\times$ and $2.3$-$5.7\times$ improvements over \emph{RealFBP} and \emph{iFDK}, respectively.
Overall, these results indicate that \method{} effectively exploits fine-grained overlap between computation and data movement, leading to high resource utilization and scalable performance. In particular, it enables high-resolution CT reconstruction in minutes on modern GPU systems.

\section{Conclusion and Future Work}
We present \method{}, a queue-aware FBP framework for high-throughput CT reconstruction on GPU systems. By modeling the reconstruction pipeline as a binary-controlled queueing system, \method{} derives an online scheduler that adaptively balances CPU and GPU workloads. \method{} achieves efficient overlap of CPU-GPU computations, host-device transfer, and I/O. It further accelerates FLT and BP with optimized GPU kernels. Experiments demonstrate up to 1.82$\times$ and 1.84$\times$ speedups on A100 and H100 systems, respectively, with efficient multi-GPU scaling. Future work will investigate \method{} to a broader range of HPC and AI workflows, where queue-aware scheduling can improve pipeline efficiency and resource utilization.


%% file: listing/fftdx.tex
\definecolor{codecomment}{RGB}{0,150,90}
\definecolor{codekeyword}{RGB}{106,76,185}
\definecolor{codeemph}{RGB}{40,70,220}
\definecolor{codestring}{RGB}{180,60,60}

\lstset{
  language=C++,
  basicstyle=\ttfamily\small,
  keywordstyle = {\bfseries \color[cmyk]{1,0.7,0,0.4}}, 
  commentstyle = {\bfseries \color[cmyk]{1,0.4,1,0}}, 
  stringstyle = {\ttfamily \color[rgb]{0,0,1}},
  numbers=left,
  numberstyle=\tiny,
  numbersep=3pt,
  lineskip=-1pt,
  breaklines=true,
  breakindent=0pt,
  columns=flexible,
  keepspaces=true,
  xleftmargin=0pt,
  xrightmargin=5pt,
  showspaces=false,
  showstringspaces=false,
  showtabs=false,
  frame=tb,
  morekeywords={__device,__global,threadIdx,blockIdx，FFTDx},
  emph={FFTDx},
  emphstyle={\bfseries \color[cmyk]{0,1,0,0}},
  emph={[2]FilteringFFTDx,PAD,MUL,UNPAD},
  emphstyle={[2]\bfseries \color[cmyk]{0.5,0.9,0,0.3}},
  escapeinside={<@}{@>}
}
\lstset{escapeinside={<@}{@>}}

\begin{figure}[t]
\centering
\begin{lstlisting}[caption={Kernel fusion for FLT using cuFFTDx library. \texttt{PAD} prepares input data for the FFT. \texttt{execute\_forward} and \texttt{execute\_inverse} perform the FFT and IFFT, respectively. \texttt{MUL} is element-wise multiplication. \texttt{UNPAD} restores and writes back the filtered projections.
},label={list:1d5pt.reorder}]
__global void FilteringFFTDx(projection, filter){ 
  td[FFTDx::elements_per_thread];   //thread init.
  td = PAD(projection, FFTDx::size);//Pad
  FFTDx::execute_forward(td);       //FFT
  td = MUL(td, filter);             //Multiplication
  FFTDx::execute_inverse(td);       //Inverse FFT
  UNPAD(td, projection);            //UnPad
}
\end{lstlisting}
\end{figure}
